\documentclass[colorlinks,upint,subscriptcorrection,varvw,hyphenate,balance,vietnamese,greek,russian,german,spanish,nohead,nofoot]{asmeconf}
\AddToHookNext{shipout/background}{\put(578,-46){\makebox(0,0)[rt]{\parbox[t]{4.2in}{\raggedleft\small
  Preprint. Submitted to the ASME Turbo Expo 2027\\ Turbomachinery Technical Conference and Exposition (paper GT2027-201077).}}}}

\hypersetup{%
	pdfauthor={Andrés Vignolo Cortabarría, Srinivas Prakash Diwanji, Roberto Agromayor, Christoph Schwingshackl, Giacomo Persico},									  %
	pdftitle={Volume-of-fluid analysis of working-fluid effects on high-speed droplet impacts in turbomachinery},                  %
	pdfkeywords={two-phase flow, liquid impingement erosion, cyclopentane, equation of state, organic Rankine cycle, compressible volume of fluid},%
	pdfsubject = {ASME Turbo Expo 2027, paper GT2027-201077},			  %
}

\allowdisplaybreaks %

\usepackage{float}
\usepackage{enumitem}
\usepackage{nicefrac}
\usepackage{siunitx}
\makeatletter
\@ifpackagelater{siunitx}{2021/05/17}%
  {\sisetup{mode=text, reset-text-family=false, reset-text-series=false, reset-text-shape=false}}%
  {\sisetup{detect-all}}%
\makeatother
\usepackage[english,capitalise,nameinlink]{cleveref}%
\newcommand{\crefp}[2]{\hyperref[#1]{\cref*{#1}#2}}%
\newcommand{\Crefp}[2]{\hyperref[#1]{\Cref*{#1}#2}}%

\providecommand{\tightlist}{\setlength{\itemsep}{0pt}\setlength{\parskip}{0pt}}%
\ifdefined\DeclareUnicodeCharacter%
  \DeclareUnicodeCharacter{03C1}{\ensuremath{\rho}}\DeclareUnicodeCharacter{2265}{\ensuremath{\geq}}%
  \DeclareUnicodeCharacter{2085}{\textsubscript{5}}\DeclareUnicodeCharacter{2010}{-}%
\fi

\begin{document}

\ConfName{Proceedings of ASME Turbo Expo 2027\linebreak Turbomachinery Technical Conference and Exposition}
\ConfAcronym{GT2027}
\ConfDate{June 20--25, 2027}
\ConfCity{Calgary, Alberta, Canada}
\PaperNo{GT2027-201077}

\title{Volume-of-Fluid Analysis of Working-Fluid Effects on High-Speed Droplet Impacts in Turbomachinery}

\NewDocumentCommand{\authorbreak}{}{\\}
\SetAuthors{%
	Andrés Vignolo Cortabarría\affil{1}\CorrespondingAuthor{andres.vignolo23@imperial.ac.uk},
    Srinivas Prakash Diwanji\affil{2},
    Roberto Agromayor\affil{2},\authorbreak
	Christoph Schwingshackl\affil{1},
    Giacomo Persico\affil{3}
	}

\SetAffiliation{1}{Imperial College London, London, United Kingdom}
\SetAffiliation{2}{Technical University of Denmark, Kongens Lyngby, Denmark}
\SetAffiliation{3}{Politecnico di Milano, Milan, Italy}

\maketitle

\keywords{two-phase flow, liquid impingement erosion, cyclopentane, equation of state, organic Rankine cycle, compressible volume of fluid}

\begin{abstract}
High-speed liquid impingements are of interest in two-phase turbomachinery due to their potential for erosion damage, yet their current understanding is almost entirely specific to water droplets in air or steam. This is because the phenomenon has mostly been associated with low-pressure steam turbine stages and with rain erosion of aircraft and aeroengines, but it is also expected in turbomachinery operating with other fluids. Such is the case of the two-phase turbines of partial-evaporation organic Rankine cycle (PEORC) power systems, whose working fluids show noteworthy differences in thermophysical properties (e.g. acoustic impedance, vapour-to-liquid density ratio). Knowledge from water--steam and water--air impacts cannot be assumed to carry over to these fluids, as erosion experiments have shown that damage depends on liquid properties. Moreover, the barotropic liquid equations of state commonly used in impact simulations have so far been calibrated for water only, and therefore their suitability for other fluids under impact conditions has not been assessed.
In this paper, a method for simulating high-speed water droplet impingements is extended to other working fluids. To this end, a general procedure is presented to calibrate barotropic liquid equations of state against isentropic data from reference equations of state. Axisymmetric compressible volume-of-fluid simulations of cyclopentane droplets in their own vapour (low-temperature PEORC turbines) are then compared with water droplets in steam (low-pressure steam turbines) and in air (rain erosion), which serve as references. Droplet diameter and impact speed are varied to isolate the effect of the working fluid.
The results indicate that cyclopentane impacts follow the same sequence of stages as water impacts, from compressive loading to lateral jetting. However, compared to water at the same impact speed, cyclopentane produces a lower surface load over a longer shock-transit time. The mean pressure at the centre of the contact area over the shock-transit time, normalised by the shock pressure, is found to collapse onto a function of the impact Mach number for all fluid pairs. Under the hypothesis that equal loads yield equal damage, erosion threshold speeds reported for water are scaled to cyclopentane and found to lie above the impact speeds expected in two-phase turbines. To the best of the authors' knowledge, this is the first numerical study of high-speed droplet impact for an organic working fluid, and a step towards assessing the erosion risk of two-phase turbines for PEORC systems.

\end{abstract}

\begin{nomenclature}[1.2cm]

\EntryHeading{Roman letters}
\entry{\(c\)}{sound speed}
\entry{\(c_p\)}{isobaric specific heat capacity}
\entry{\(C_{\mathrm{D}}\)}{drag coefficient}
\entry{\(d\)}{droplet diameter}
\entry{\(E_{\mathrm{k}}\)}{kinetic energy of the droplet}
\entry{\(F\)}{force on the whole wall}
\entry{\(I\)}{impulse}
\entry{\(k\)}{slope of the shock-speed relation}
\entry{\(K\)}{bulk modulus of the liquid}
\entry{\(\ell\)}{stator passage length}
\entry{\(M_{\mathrm{g}}\)}{effective molar mass of the gas model}
\entry{\(n\)}{exponent of the Tait equation}
\entry{\(p\)}{overpressure above the undisturbed pressure \(p_{\mathrm{o}}\)}
\entry{\(P\)}{turbine power}
\entry{\(r\)}{radial coordinate}
\entry{\(R\)}{droplet radius}
\entry{\(t\)}{time from first wetting}
\entry{\(T\)}{shock-transit time}
\entry{\(U_{\mathrm{sh}}\)}{shock speed}
\entry{\(v\)}{speed towards the wall}
\entry{\(z\)}{axial coordinate, normal to the wall}
\entry{\(Z\)}{acoustic impedance}
\EntryHeading{Greek letters}
\entry{\(\beta\)}{geometric contact angle}
\entry{\(\gamma\)}{ratio of isentropic to isothermal bulk modulus}
\entry{\(\Delta t\)}{time step}
\entry{\(\Delta v\)}{droplet-to-vapour slip speed}
\entry{\(\Delta z\)}{wall-normal size of the smallest cell}
\entry{\(\mu\)}{viscosity}
\entry{\(\rho\)}{density}
\entry{\(\sigma\)}{surface tension}
\entry{\(\tau\)}{time in units of \(T\)}
\EntryHeading{Subscripts}
\entry{\(\mathrm{a}\)}{at shock detachment}
\entry{\(\mathrm{c}\)}{at the wall centre}
\entry{\(\mathrm{cl}\)}{at the contact line}
\entry{\(\mathrm{e}\)}{at the stator passage exit}
\entry{\(\mathrm{fit}\)}{predicted value from a correlation}
\entry{\(\mathrm{g}\)}{gas}
\entry{\(\max\)}{maximum}
\entry{\(\mathrm{o}\)}{undisturbed state}
\entry{\(\mathrm{sh}\)}{shock}
\entry{\(\mathrm{W}\)}{from Wagner's law}
\entry{\(\mathrm{wh}\)}{water hammer}
\entry{\(50\)}{when half of the impulse is delivered}
\EntryHeading{Superscripts and operators}
\entry{\(\bullet^*\)}{normalised}
\entry{\(\overline{\bullet}\)}{temporal mean over the analysis window \(0 \leq t \leq T\)}
\entry{\(\langle\bullet\rangle\)}{spatial mean over the droplet}
\EntryHeading{Dimensionless groups}
\entry{CFL}{Courant--Friedrichs--Lewy number}
\entry{Ma}{Mach number}
\entry{Oh}{Ohnesorge number}
\entry{Re}{Reynolds number}
\entry{We}{Weber number}

\end{nomenclature}

\section{Introduction}\label{sec:intro}

High-speed liquid impingements (HSLI) are of significant interest in many engineering applications. In particular, repeated impacts of droplets or pulsed liquid jets can lead to liquid impingement erosion (LIE)~\cite{totten_liquid_2017}, which can compromise the function of a component (e.g. aerodynamic performance~\cite{keegan_erosion_2013,burson-thomas_water_2019,marzbali_liquidsolid_2023}, optical properties~\cite{fyall_practical_1966}) and its mechanical integrity~\cite{marzbali_liquidsolid_2023}.%

Interest in LIE started in the 1920s for low-pressure steam turbines~\cite{cook_erosion_1928}, where condensate collects on stator blades and breaks up into droplets that hit the leading edges of the rotor~\cite{ryzhenkov_erosion_2011,ahmad_experimental_2013}. Between the 1940s and the 1960s it reached the aerospace industry, as transonic and supersonic flight speeds made raindrops jeopardise radomes, leading edges and missiles~\cite{totten_liquid_2017,fyall_practical_1966,gohardani_impact_2011}. In the past decades LIE has also been identified in wind turbines~\cite{keegan_erosion_2013,ibrahim_water_2019}, aeroengine fan blades~\cite{burson-thomas_water_2019}, the pipework of nuclear power plants~\cite{ikohagi_advanced_2010} and gas-turbine compressors with inlet fogging~\cite{marzbali_liquidsolid_2023}. In these applications water (in steam or air) is the eroding substance, which explains why most experiments and models of HSLI and LIE are restricted to water in a low-density gas~\cite{totten_liquid_2017,marzbali_liquidsolid_2023}, and the phenomenon is sometimes restrictively referred to as water droplet erosion.

Nonetheless, LIE is not limited to water. It can also occur in vapour turbines with metallic working fluids, such as sodium or mercury~\cite{totten_liquid_2017}, and it is a concern for technologies involving organic fluids, such as the two-phase turbines of partial-evaporation organic Rankine cycle (PEORC) power systems~\cite{gioia_optimal_2026}. The risk of LIE has so far held back two-phase turbo-expanders~\cite{tammone_preliminary_2023}.

Organic fluids differ notably from water in their thermophysical properties, and LIE experiments have shown that damage depends on the acoustic impedance and the viscosity of the liquid~\cite{rochester_influence_1974}. Furthermore, the vapour of some of these substances is significantly denser than air or steam, which could affect the gas cushioning of the impact~\cite{hicks_liquidsolid_2013}. It is therefore not trivial whether HSLI knowledge from water--steam and water--air impacts can be transferred to organic fluids for PEORC applications.

Experimental characterisation of HSLI loads is inherently challenging, even for water. Direct measurements of the wall pressure under single droplets are usually not available at the speeds and diameters of interest for many applications~\cite{tretola_unveiling_2022}, and the few data available are, to the best of the authors' knowledge, all for water~\cite{rochester_influence_1974}. Experiments with organic fluids would pose additional difficulties, such as the need to attain saturation conditions and, depending on the fluid, safety and environmental constraints (e.g. flammability or toxicity). In this context, computational fluid dynamics (CFD) is a useful tool to study the evolution of the pressure distribution in HSLI. Compressible-flow simulations go back to finite-difference computations conducted in the 1970s~\cite{hwang_high-speed_1977}. More recent contributions have introduced interface tracking and prediction of jetting~\cite{haller_computational_2002} and the use of multiphase Euler solvers~\cite{sanada_computational_2011,sarker_numerical_2026}. In particular, the volume-of-fluid (VOF) method has been used in several recent studies~\cite{marzbali_high-speed_2020,tretola_unveiling_2022,gonzalez-avila_pressure_2024,liu_simulation_2024,marzbali_effect_2025}. However, as with experimental data, most of these works deal with water. To the best of the authors' knowledge, the only other liquid considered is tin~\cite{soulard_high_2021}, and no organic fluid has been studied. Moreover, the barotropic equations of state used for the liquid have been calibrated for water only, and their suitability for other fluids has not been assessed. Consequently, high-speed impacts of droplets of organic fluids in their own vapour remain uncharacterised, and it is unclear how the resulting loads compare with those of water droplets in steam or air.

This work addresses this gap for the particular case of cyclopentane, a suitable organic substance for PEORC systems~\cite{tammone_preliminary_2023}. Its properties show significant differences from those of water, with half the acoustic impedance, a saturated vapour 26 times denser than the steam of a low-pressure turbine, and a compressibility that is strongly dependent on the thermodynamic path. The impact of cyclopentane droplets in cyclopentane vapour on a rigid wall is compared to that of water droplets in steam and in air. The method established by different authors in previous work~\cite{haller_computational_2002,marzbali_high-speed_2020,tretola_unveiling_2022} is extended to other liquids. Barotropic equations of state are calibrated against reference isentropic compression data, and a matrix of 42 cases with different droplet sizes and impact speeds is simulated with an axisymmetric compressible VOF method. To the best of the authors' knowledge, these are the first simulations of HSLI for an organic working fluid.

The paper is organised as follows. \Cref{sec:theory} summarises HSLI theory relevant for this work. \Cref{sec:method} presents the modelling approach, including the simulation cases, calibration of the equations of state and the numerical method, while \cref{sec:verification} covers the convergence study and the assessment against theory and literature. Finally, \cref{sec:results} presents and discusses the results and their implications for PEORC turbines, and \cref{sec:conclusions} draws the main conclusions of this work.

\section{Theory of high-speed droplet impacts}\label{sec:theory}

This section summarises the theory of high-speed droplet impacts relevant to this work. The impact stages and their time scales are described, the impact pressure and the shock speed are introduced, and the available knowledge for liquids other than water is reviewed.

\subsection{Kinematics: impact stages and time scales}\label{sec:times}

HSLI of droplets is commonly simplified to a spherical droplet of diameter \(d_{\mathrm{o}} = 2R\) impinging perpendicularly on a surface at speed \(v_{\mathrm{o}}\). Although real droplets will deform in the gas flow prior to impact~\cite{pilch_use_1987}, the spherical (or cylindrical) case is a reference for most analytical~\cite{heymann_high-speed_1969,lesser_analytic_1981} and numerical~\cite{haller_computational_2002,marzbali_high-speed_2020,tretola_unveiling_2022} models, and experimental evidence shows that the physical understanding gained from spherical and cylindrical droplets carries over to other shapes~\cite{field_studies_1985}. Normal impacts are usually considered based on the premise that LIE is governed by the normal component of the impact speed~\cite{fyall_practical_1966,gohardani_impact_2011}.

\begin{figure}[!tb]
\centering
\includegraphics[width=\columnwidth]{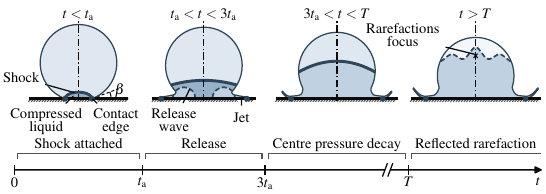}
\caption{Schematic of the main stages and wave fronts during a high-speed droplet impact on a rigid wall (not to scale).}\label{fig:impact}
\end{figure}

A characteristic sequence of events for a high-speed droplet impact~\cite{lesser_impact_1983,field_studies_1985,field_liquid_1999} is shown in \cref{fig:impact}. Initially, the edge of the contact area between the wall and the droplet moves faster than the speed of sound in the liquid, due to the low contact angle with the wall (\(\beta\)). A highly compressed liquid region forms, bounded by a shock front that stays attached to the wall and travels at a speed \(U_{\mathrm{sh}}\). This shock can be interpreted by means of Huygens' principle as the envelope of the wavelets sent out from each point of the wall as the contact edge passes through~\cite{lesser_analytic_1981,lesser_impact_1983}. For an undeformed sphere (i.e. a perfectly compressible liquid~\cite{adler_liquid_1977}) the contact area is a circle of radius \(R\sin(\beta) = \sqrt{2Rv_{\mathrm{o}}t - ( v_{\mathrm{o}}t )^2} \approx \sqrt{2Rv_{\mathrm{o}}t}\) expanding outwards at a speed \(v_{\mathrm{o}}\cot(\beta) \approx \sqrt{R v_{\mathrm{o}}/(2t)}\)~\cite{burson-thomas_importance_2019}.  Subsequently, the contact edge slows down and is eventually overtaken by the internal shock wave, which detaches from the wall and moves towards the back of the droplet. Concurrently, lateral jetting begins, with thin high-speed lamellae leaving the contact edge at several times the impact speed~\cite{field_studies_1985,field_effects_1989}. The contact line at the root of the lamella follows Wagner's law, \( r_{\mathrm{W}} = \sqrt{3Rv_{\mathrm{o}}t} \)~\cite{riboux_experiments_2014}, a factor \(\sqrt{3/2}\) above the geometric radius.

Several analytical conditions have been proposed to predict when the shock detaches from the contact edge and jetting can begin. An acoustic approach~\cite{bowden_brittle_1964} equates the speed of the edge over the liquid surface to the shock speed, yielding a critical contact angle \( \beta_{\mathrm{a}} = \arcsin{ \left( \mathrm{Ma}_{\mathrm{sh}} \right) }\), where \(\mathrm{Ma}_{\mathrm{sh}} = {v_{\mathrm{o}}}/{U_{\mathrm{sh}}}\) is the impact Mach number. This condition is reached at the time
\begin{equation}
t_{\mathrm{a}} = \frac{R}{v_{\mathrm{o}}}\left(1 - \sqrt{1 - \mathrm{Ma}_{\mathrm{sh}}^2}\,\right) \approx \frac{R\,v_{\mathrm{o}}}{2U_{\mathrm{sh}}^2}.
\label{eq:ta}
\end{equation}
More detailed analyses place shock detachment slightly earlier than given by \cref{eq:ta}~\cite{heymann_high-speed_1969,lesser_analytic_1981,lesser_impact_1983}, whereas experiments have found jetting to be delayed from that condition~\cite{field_effects_1989,adler_liquid_1977}, and compliant targets further delay detachment~\cite{field_effects_1989,lesser_analytic_1981}. In this work, the condition given by \cref{eq:ta} is taken as the time of shock detachment and used as a meaningful time scale.

As jetting progresses, a pressure release front expands from the contact line into the droplet, eventually reaching the centre of the contact area at about \(3\,t_{\mathrm{a}}\), releasing the pressure over the target~\cite{field_liquid_1999}. Meanwhile, the shock front continues moving towards the back of the droplet, with its ends running along the droplet's free surface. Due to the large acoustic impedance mismatch between the liquid and the gas, the free surface confines the wave inside the droplet and reflects it~\cite{obreschkow_confined_2011,wu_high-speed_2018}. Eventually, the shock front reaches the back of the droplet at the shock-transit time
\begin{equation}
T = \frac{d_{\mathrm{o}}}{U_{\mathrm{sh}}}.
\label{eq:transit}
\end{equation}
It is then reflected inwards as a rarefaction and focused on the axis (for cylindrical droplets at one third of the diameter from the back~\cite{wu_high-speed_2018}). This can produce cavitation within the droplet~\cite{field_cavitation_2012,obreschkow_confined_2011,wu_high-speed_2018}, and has been suggested to add to erosion damage~\cite{field_cavitation_2012}. Here, the analysis is restricted to the compressive stage (\({0 \le t \le T}\)). It comprises the shock loading on which the water-hammer pressure and common LIE incubation models are based, and precedes the reflected rarefaction, whose cavitation is not modelled.

\subsection{Impact pressure and shock speed}\label{sec:wh}

The high pressure resulting from liquid compression occurring during HSLI is one of the LIE mechanisms~\cite{field_liquid_1999}. Cook~\cite{cook_erosion_1928} first suggested this by applying the known water-hammer relation for pipe flow to a cylindrical (one-dimensional) column of liquid hitting a solid, for which a weak wave travelling at the undisturbed speed of sound \( c_{\mathrm{o}} \) produces the overpressure
\begin{equation}
p_{\mathrm{wh}} = \rho_{\mathrm{o}} c_{\mathrm{o}} v_{\mathrm{o}},
\label{eq:wh}
\end{equation}
usually termed the (one-dimensional) water-hammer pressure.
However, the speed of sound in most liquids increases with compression, and at the speeds of interest for HSLI the shock speed \( U_{\mathrm{sh}} \) must be considered~\cite{heymann_shock_1968,field_liquid_1999}. Ackeret~\cite{ackeret_experimental_1945} gave this an explicit form by considering the conservation of mass and momentum across the shock interface, which result in
\begin{equation}
\rho_{\mathrm{o}} U_{\mathrm{sh}} = \rho_{\mathrm{sh}} (U_{\mathrm{sh}} - v_{\mathrm{o}}), \qquad p_{\mathrm{sh}} = \rho_{\mathrm{o}} U_{\mathrm{sh}} v_{\mathrm{o}},
\label{eq:shock}
\end{equation}
where \(\rho_{\mathrm{sh}}\) is the density of the compressed fluid behind the shock and \(p_{\mathrm{sh}}\) is the shock-corrected water-hammer pressure, referred to as the shock pressure.
Solving for \(p_{\mathrm{sh}}\) requires providing closure by means of a constitutive equation. In the general case, in combination with the energy balance, the jump conditions yield a locus of shock states as a function of impact speed, termed the Hugoniot curve of the liquid. At the impact speeds of this study (\(v_{\mathrm{o}}/c_{\mathrm{o}}\lesssim 0.2\)), the shocks are weak and can be reasonably modelled as isentropic, and a barotropic isentropic constitutive law suffices to solve \cref{eq:shock}. Ackeret~\cite{ackeret_experimental_1945} approximated this by means of isothermal data for water, arguing that the heating on impact is small. Alternatively, Heymann~\cite{heymann_shock_1968} fitted shock data for water to a linear expression for the shock speed, obtaining \(U_{\mathrm{sh}} = c_{\mathrm{o}} + k v_{\mathrm{o}}\) with \(k \approx 2\). However, this method requires experimental data to be available for the appropriate speed range, and is valid up to \( {v_{\mathrm{o}}}/{c_{\mathrm{o}}}=\num{1.2} \) for water~\cite{heymann_high-speed_1969}.

In the case of a droplet, high pressures of a similar order to the one-dimensional case arise. However, the expanding contact area generates highly transient and non-uniform pressure profiles on the target~\cite{lesser_impact_1983,field_studies_1985}, with the highest pressure predicted behind the contact edge~\cite{heymann_high-speed_1969,lesser_impact_1983,field_liquid_1999}. Heymann~\cite{heymann_high-speed_1969} estimated that the impact pressure at the contact edge stays close to \( p_{\mathrm{sh}} \) until the contact angle reaches about half of its value at detachment, and then rises to at least about \(2.75\,p_{\mathrm{wh}}\) at shock detachment. Direct measurements under a single droplet are few and, to the best of the authors' knowledge, all for water. For example, Rochester and Brunton~\cite{rochester_influence_1974} used a piezoelectric gauge and recorded a centre pressure of about \(0.7\,p_{\mathrm{wh}}\) under a two-dimensional drop. More recent experiments obtain the load indirectly, by combining data with a modelling approach (e.g. high-speed images matched by compressible simulations~\cite{gonzalez-avila_pressure_2024}, full-field solid displacement measurements~\cite{burson-thomas_investigating_2023}). Numerical works have mostly reported the maximum wall pressure, often correlated with the impact conditions as a local measure of the damage~\cite{marzbali_high-speed_2020,liu_simulation_2024,tretola_unveiling_2022}.

\subsection{Liquids other than water}\label{sec:liquids}
Most work on HSLI deals with water, but erosion tests with other liquids have shown damage to depend on their acoustic impedance (\( Z_{\mathrm{o}}=\rho_{\mathrm{o}} c_{\mathrm{o}} \)) and viscosity (\(\mu\))~\cite{rochester_influence_1974}.

Heymann's analysis of the attached stage~\cite{heymann_high-speed_1969} suggests how the liquid properties take part in the impingement process. In his analysis, when normalising by the acoustic scales (i.e. \(p_{\mathrm{wh}}\) and \(c_{\mathrm{o}}\)), the pressure at the contact edge depends on the liquid properties only through the slope \(k\) of its shock speed equation. Although Heymann's analysis is restricted to two-dimensional, inviscid and quasi-steady impacts, and holds only while the shock is attached (\(0 < t < t_{\mathrm{a}}\)), it indicates that a scaling law between liquids is possible if the variable shock speed is considered.

Models for later impact stages also show restricted dependence on the liquid properties. After shock detachment, for \(t_{\mathrm{a}} \ll t \ll {R}/{v_{\mathrm{o}}}\), an inviscid, incompressible model combining Wagner's law with the unsteady Bernoulli equation predicts the pressure at the impact point to be \(\nicefrac{1}{2}\,\rho_{\mathrm{o}} v_{\mathrm{o}}^2 + \sqrt{6}/(2\pi)\,\rho_{\mathrm{o}} v_{\mathrm{o}}^{\nicefrac{3}{2}} d_{\mathrm{o}}^{\nicefrac{1}{2}}\,t^{-\nicefrac{1}{2}}\)~\cite{cheng_drop_2022}. Here, only the liquid's density is significant, and the pressure is predicted to decay as \( t^{-\nicefrac{1}{2}} \).

\section{Modelling and numerical method}\label{sec:method}

This section introduces the modelling approach selected to compare high-speed droplet impacts consistently across different working fluids. The fluid pairs and the simulation matrix are defined, the calibration of the equations of state is presented, and the compressible VOF numerical set-up is described.

\subsection{Impact conditions and simulation cases}\label{sec:runs}

This work compares droplet impacts for three combinations of liquid and gas phases, representative of different applications: cyclopentane in its own vapour (two-phase PEORC turbines), water in steam (low-pressure steam turbine stages, nuclear power plant pipework), and water in air (wind turbines, aircraft, aeroengine fan blades, gas turbines). Combinations are herein labelled CC, WW and WA, respectively. For each pair, an undisturbed reference state consistent with the relevant applications is defined to set the properties of the gas and the liquid prior to impact (\cref{tab:states}). For the CC and WW cases, the droplet is considered to be saturated liquid in its own saturated vapour. The saturation pressure of the CC cases is compatible with the turbine designs of Tammone et al.~\cite{tammone_preliminary_2023} and Cioffi et al.~\cite{cioffi_extension_2026} for a geothermal application, while that of the WW cases is representative of the low-pressure section of a steam turbine in a superheated cycle. For the WA cases, both the liquid and the gas are considered to be at ambient conditions, typical of rain erosion. The properties of each state are obtained from the reference equations of state discussed in \cref{sec:law}, except for the constants of the liquid and gas models (\(K_{\mathrm{o}}\), \(n\), \(M_{\mathrm{g}}\) and \(c_{p,\mathrm{g}}\)), which are fitted as described there. Compared with WW and WA, CC combines a liquid of about half the acoustic impedance with a gas more than twice as dense as air and about 26 times denser than steam.

\begin{table}[!t]
\caption{States and properties of the three fluid pairs. \(\rho_{\mathrm{g}}\) and \(c_{\mathrm{g}}\) are those of the gas at rest.}\label{tab:states}
\centering\footnotesize
\begin{tabular*}{\columnwidth}{@{\extracolsep{\fill}}l c c c@{}}
\toprule
 & Cyclopentane & Water & Water \\
 & in vapour (CC) & in steam (WW) & in air (WA) \\
\midrule
\multicolumn{4}{@{}l}{\textit{Undisturbed state}} \\
Temperature {[}\si{\kelvin}{]} & 320.3 & 327.1 & 298.2 \\
\(p_{\mathrm{o}}\) {[}\si{\kilo\pascal}{]} & 94.4 & 15.0 & 101.3 \\
\midrule
\multicolumn{4}{@{}l}{\textit{Liquid}} \\
\(\rho_{\mathrm{o}}\) {[}\si{\kilogram\per\cubic\meter}{]} & 718.0 & 986.2 & 997.0 \\
\(c_{\mathrm{o}}\) {[}\si{\meter\per\second}{]} & 1091 & 1546 & 1497 \\
\(Z_{\mathrm{o}}\) {[}\si{\mega\pascal\second\per\meter}{]} & 0.78 & 1.52 & 1.49 \\
\(\gamma\) {[}--{]} & 1.415 & 1.044 & 1.011 \\
\(K_{\mathrm{o}}\) {[}\si{\mega\pascal}{]} & 873 & 2361 & 2210 \\
\(n\) {[}--{]} & 9.26 & 6.73 & 6.98 \\
\(\mu\) {[}\si{\milli\pascal\second}{]} & 0.255 & 0.512 & 0.890 \\
\(\sigma\) {[}\si{\milli\newton\per\meter}{]} & 18.8 & 67.3 & 72.1 \\
\midrule
\multicolumn{4}{@{}l}{\textit{Gas}} \\
\(\rho_{\mathrm{g}}\) {[}\si{\kilogram\per\cubic\meter}{]} & 2.572 & 0.100 & 1.184 \\
\(c_{\mathrm{g}}\) {[}\si{\meter\per\second}{]} & 199 & 446 & 346 \\
\(M_{\mathrm{g}}\) {[}\si{\kilogram\per\kilo\mole}{]} & 72.55 & 18.10 & 28.97 \\
\(c_{p,\mathrm{g}}\) {[}\si{\joule\per\kilogram\per\kelvin}{]} & 1604 & 1887 & 1002 \\
\bottomrule
\end{tabular*}
\end{table}

\begin{figure}[!tb]
\centering
\includegraphics[width=\columnwidth]{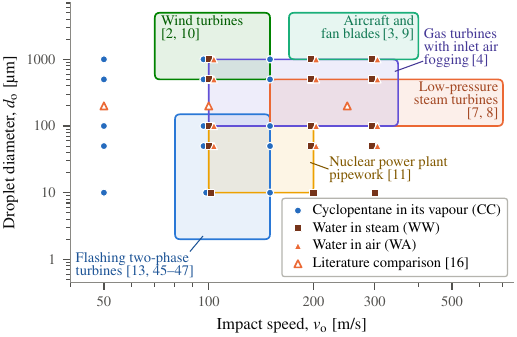}
\caption{Map of typical impact conditions for different applications involving HSLI of droplets, and simulation cases for this work.}\label{fig:runmap}
\end{figure}

The droplet diameter and the impact speed are varied parametrically for each fluid pair. Several references for typical ranges are available for water droplets in steam or in air, and are summarised in \cref{fig:runmap}. Information is however scarce for PEORC turbines, and based on design calculations. Welch and Boyle~\cite{welch_new_2009} estimate maximum droplet impact speeds in the range of \SIrange{91}{152}{\meter\per\second} in a flashing axial impulse turbine. Furthermore, the mean-line cyclopentane turbine designs presented by Tammone et al.~\cite{tammone_preliminary_2023} yield mean-line blade speeds of \SIrange{80}{86}{\meter\per\second}. Therefore, a tentative representative speed range of \SIrange{80}{150}{\meter\per\second} is proposed. For droplet diameters, Elliott~\cite{elliott_theory_1982} reports a \SI{2.4}{\micro\meter} mass-median diameter measured in steam-and-water nozzles, and the mean-line design of Tammone et al.~\cite{tammone_preliminary_2023} gives an estimate of about \SI{5}{\micro\meter} for cyclopentane.%

In this work, the range of diameters considered is based on an order-of-magnitude estimate of aerodynamic droplet break-up in an accelerating channel such as a stator blade passage, following a similar approach to Parisi et al.~\cite{parisi_design_2026}. Assuming constant fluid properties, the vapour accelerates uniformly from rest to the exit speed \(v_{\mathrm{e}}\) over a passage of length \(\ell\), corresponding to an acceleration \(v_{\mathrm{e}}^2/(2\ell)\). As the vapour accelerates, it drags along the droplets, which lag behind the gas by a slip speed \(\Delta v\). For low Ohnesorge number (\(\mathrm{Oh} = \mu/\sqrt{\rho_{\mathrm{o}}\sigma d} < 0.1\)), droplet break-up has been reported to occur for \(\mathrm{We}_{\mathrm{g}}\gtrsim 12\)~\cite{pilch_use_1987}, where \(\mathrm{We}_{\mathrm{g}} = \rho_{\mathrm{g}}\,\Delta v^{2} d/\sigma\) is the aerodynamic Weber number, \(\rho_{\mathrm{g}}\) is the density of the surrounding gas, \(d\) the droplet diameter and \(\sigma\) the surface tension. Equating the aerodynamic drag and pressure-gradient (buoyancy) forces with the inertial force needed to accelerate the droplet, and expressing \(\Delta v\) in terms of \(\mathrm{We}_{\mathrm{g}}\), yields the maximum stable diameter
\begin{equation}
    d_{\max} = \sqrt{\frac{3 C_{\mathrm{D}} \mathrm{We}_{\mathrm{g}} \ell \sigma}{2\left(\rho_{\mathrm{o}}-\rho_{\mathrm{g}}\right)v_{\mathrm{e}}^{2}}},
    \label{eq:dmax}
\end{equation}
where \(C_{\mathrm{D}}\) is the drag coefficient of a sphere.
For geometrically similar turbines operating at the same conditions, the power scales with the flow area, and therefore with the square of the stator chord. Since the passage length scales with the chord, \(\ell \propto \sqrt{P}\), with \(P\) the turbine power, and \( d_{\max}\propto P^{\nicefrac{1}{4}} \). Based on this order-of-magnitude analysis and the sphere drag correlation of Morsi and Alexander~\cite{morsi_investigation_1972}, \(d_{\max}\) is estimated in the range of \SIrange{25}{150}{\micro\meter} for turbines of \SIrange{0.1}{10}{\mega\watt} with stator-exit Mach numbers of 1.2 to 1.8, and the diameter range for PEORC flashing turbines is tentatively established from \SIrange{2}{150}{\micro\meter}, as shown in \cref{fig:runmap}.

In light of the characteristic ranges established in \cref{fig:runmap}, 42 simulation cases are defined, as shown in the same figure and detailed in \cref{tab:cases} alongside the shock speed \(U_{\mathrm{sh}}\) (obtained from \cref{eq:shock}), the impact Mach number (\(\mathrm{Ma}_{\mathrm{sh}} = v_{\mathrm{o}}/U_{\mathrm{sh}}\)), the gas Mach number (\(\mathrm{Ma}_{\mathrm{g}} = v_{\mathrm{o}}/c_{\mathrm{g}}\)), the Reynolds number (\(\mathrm{Re} = \rho_{\mathrm{o}} v_{\mathrm{o}} d_{\mathrm{o}}/\mu\)) and the Weber number of the liquid (\(\mathrm{We} = \rho_{\mathrm{o}} v_{\mathrm{o}}^2 d_{\mathrm{o}}/\sigma\)). The selected cases result from a compromise of three objectives: (i) preserving technological relevance (fluid pairs covering the corresponding application ranges), (ii) physical overlap among impact conditions for the different fluids and (iii) non-dimensional overlap in terms of \(\mathrm{Ma}_{\mathrm{sh}}\).

The simulation matrix includes some out-of-range cases, selected to increase non-dimensional and physical overlap, and to test changes in diameter over two orders of magnitude. In particular, the CC cases include large droplets of \SI{500}{\micro\meter} and \SI{1}{\milli\meter}, which provide overlap with rain-erosion cases and serve as a hypothetical upper bound. Such coarse droplets could be shed from liquid films at stator trailing edges. Sauter mean diameters from about 50 to several hundred micrometres have been measured downstream of trailing edges \SIrange{0.5}{2.5}{\milli\meter} thick (larger for thicker edges and lower gas speeds)~\cite{gepperth_ligament_2012,safiullah_investigation_2025}. They could reach the rotor before secondary aerodynamic break-up is completed if the break-up time exceeds the residence time in the stator--rotor gap. The lowest CC speed (\SI{50}{\meter\per\second}) represents an extreme low-speed condition. It lies between two WA cases in terms of \(\mathrm{Ma}_{\mathrm{sh}}\) and closely matches the \SI{100}{\meter\per\second} WW case in terms of \(\mathrm{Ma}_{\mathrm{g}}\). As detailed in \cref{sec:setup}, it further serves as a design point for meshing, since slow impacts exhibit the shortest early impact stage and therefore require the highest resolution in proportion to droplet size. Three additional WA cases of \SI{200}{\micro\meter} droplets at 50, 100 and \SI{250}{\meter\per\second} are considered to reproduce the simulations presented by Tretola and Vogiatzaki~\cite{tretola_unveiling_2022}. These are used for the assessment of the numerical method, as detailed in \cref{sec:verification}.

\begin{table}[!t]
\caption{Simulation cases. \(\mathrm{Re}\) and \(\mathrm{We}\) are given as ranges over the diameters of each row.}\label{tab:cases}
\centering\footnotesize\setlength{\tabcolsep}{2.5pt}
\begin{tabular*}{\columnwidth}{@{\extracolsep{\fill}}l S[table-format=3.0] l S[table-format=1.3] S[table-format=4.0] S[table-format=1.2] r@{\extracolsep{0pt}\,--\,}l!{\extracolsep{\fill}} r@{\extracolsep{0pt}\,--\,}l@{}}
\toprule
 & {\(v_{\mathrm{o}}\)} & \(d_{\mathrm{o}}\) & {\(\mathrm{Ma}_{\mathrm{sh}}\)} & {\(U_{\mathrm{sh}}\)} & {\(\mathrm{Ma}_{\mathrm{g}}\)} & \multicolumn{2}{c}{\(\mathrm{Re}/10^3\)} & \multicolumn{2}{c}{\(\mathrm{We}/10^3\)} \\
 & {{[}\si{\meter\per\second}{]}} & {[}\si{\micro\meter}{]} & {{[}--{]}} & {{[}\si{\meter\per\second}{]}} & {{[}--{]}} & \multicolumn{2}{c}{{[}--{]}} & \multicolumn{2}{c}{{[}--{]}} \\
\midrule
\multicolumn{10}{@{}l}{\textit{Simulation matrix}} \\
CC & 50 & 10, 50, 100, 500, 1000 & 0.041 & 1231 & 0.25 & 1.4 & 140 & 0.96 & 96 \\
 & 100 & 10, 50, 100, 500, 1000 & 0.074 & 1360 & 0.50 & 2.8 & 280 & 3.8 & 380 \\
 & 150 & 10, 50, 100, 500, 1000 & 0.101 & 1481 & 0.75 & 4.2 & 420 & 8.6 & 860 \\
WW & 100 & 10, 50, 100, 500, 1000 & 0.057 & 1740 & 0.22 & 1.9 & 190 & 1.5 & 150 \\
 & 200 & 10, 50, 100, 500, 1000 & 0.103 & 1933 & 0.45 & 3.9 & 390 & 5.9 & 590 \\
 & 300 & 10, 50, 100, 500, 1000 & 0.141 & 2123 & 0.67 & 5.8 & 580 & 13 & 1300 \\
WA & 100 & \phantom{10, }50, 100, 500, 1000 & 0.059 & 1686 & 0.29 & 5.6 & 110 & 6.9 & 140 \\
 & 200 & \phantom{10, }50, 100, 500, 1000 & 0.106 & 1885 & 0.58 & 11 & 220 & 28 & 550 \\
 & 300 & \phantom{10, }50, 100, 500, 1000 & 0.144 & 2081 & 0.87 & 17 & 340 & 62 & 1200 \\
\midrule
\multicolumn{10}{@{}l}{\textit{Literature comparison}} \\
WA & 50 & 200 & 0.031 & 1589 & 0.14 & \multicolumn{2}{c}{11} & \multicolumn{2}{c}{6.9} \\
 & 100 & 200 & 0.059 & 1686 & 0.29 & \multicolumn{2}{c}{22} & \multicolumn{2}{c}{28} \\
 & 250 & 200 & 0.126 & 1983 & 0.72 & \multicolumn{2}{c}{56} & \multicolumn{2}{c}{170} \\
\bottomrule
\end{tabular*}
\end{table}

For each simulation, the time origin is taken at first wetting, defined as the first time step where the wetted radius is equal to or greater than \(R/500\), that is, the radial resolution at the point of contact (\cref{sec:setup}). The load on the wall is analysed over the compressive stage (\(0 \le t \le T\)), for which the centre impulse is computed as \(I_{\mathrm{c}} = \overline{p}_{\mathrm{c}} T\), where \(p_{\mathrm{c}}\) is the pressure at the centre of the contact area, \(\overline{p}_{\mathrm{c}}\) is its time-average over the analysis window and \(T\) is the shock-transit time defined in \cref{eq:transit}. Unless otherwise noted, quantities are presented in normalised form, identified by an asterisk: pressures are normalised by the shock pressure \(p_{\mathrm{sh}}\), impulses by \(p_{\mathrm{sh}}T\), forces by \(p_{\mathrm{sh}}\,\pi R^2\), lengths by \(R\), and the kinetic energy of the droplet (\(E_{\mathrm{k}}\)) by its initial value (\(\nicefrac{2}{3}\pi R^3 \rho_{\mathrm{o}} v_{\mathrm{o}}^{2}\)). Time is normalised in two complementary forms: by means of the shock-transit time (acoustic time, \(\tau = t/T\)) and by means of the impact parameters (convective time, \(t^* = v_{\mathrm{o}} t/d_{\mathrm{o}}\)). The former normalises the analysis window (\(0\leq \tau \leq 1\)), while the latter generalises Wagner's law for the different impact conditions (\(r_{\mathrm{W}}^* = \sqrt{6\,t^*}\)). The two are related by \(t^* = \mathrm{Ma}_{\mathrm{sh}}\,\tau\).

\subsection{Equations of state and transport properties}\label{sec:law}

Equilibrium thermodynamic data for cyclopentane, water and air are obtained from reference equations of state~\cite{gedanitz_speed_2015,wagner_iapws_2002,lemmon_thermodynamic_2000}. These are multiparameter fundamental equations explicit in the Helmholtz energy, evaluated using CoolProp~\cite{bell_pure_2014}. Although CFD simulations could query CoolProp directly, simplified equations of state are used to reduce computational cost and enhance numerical stability. The gas phases are modelled as perfect gases. Their effective molar mass \(M_{\mathrm{g}}\) and isobaric specific heat capacity \(c_{p,\mathrm{g}}\) are calibrated to match the density and speed of sound at the reference state, yielding the values in \cref{tab:states}.

The liquid is instead modelled as a barotropic fluid by means of the Tait--Murnaghan equation of state~\cite{murnaghan_compressibility_1944,cole_underwater_1948}, as commonly done in the HSLI literature~\cite{marzbali_high-speed_2020,tretola_unveiling_2022,marzbali_effect_2025}. The model is based on assuming that the bulk modulus of the liquid (\(K=\rho\,dp/d\rho\)) is linear in pressure (\(K=K_{\mathrm{o}} + np\)), which yields
\begin{equation}
p = \frac{K_{\mathrm{o}}}{n}\left[\left(\frac{\rho}{\rho_{\mathrm{o}}}\right)^{n} - 1\right],
\label{eq:tait}
\end{equation}
where \(K_{\mathrm{o}}\) and \(n\) are fitted constants. Of these, \(K_{\mathrm{o}}\) approximates the bulk modulus of the undisturbed state and \(n\) is a stiffness exponent.
A particular advantage of the Tait--Murnaghan equation is that it keeps the stiffness of the liquid monotonically increasing with pressure over the whole fitted range and beyond (if extrapolated), which makes it a robust approach for CFD simulations.

In the context of HSLI, liquid compressions are reasonably modelled as isentropic, since the liquid is compressed within nanoseconds. Data should therefore be sampled along the isentrope defined by the undisturbed reference state. Published constants are however usually fitted to isothermal experimental data~\cite{dymond_tait_1988}. This is also the case for water, where the Tait constants usually used (e.g.~\cite{hwang_high-speed_1977,marzbali_high-speed_2020,tretola_unveiling_2022,liu_simulation_2024,marzbali_effect_2025}) seem to stem from the fit presented by Cole~\cite{cole_underwater_1948}, which uses isothermal data. For water, the distinction between isentropic and isothermal compressions is of little consequence, since the ratio of the corresponding bulk moduli \(\gamma\) is in the range of \numrange{1.01}{1.04} at the states considered in this work. Nonetheless, this argument does not hold for other fluids. In particular, for cyclopentane at the turbine state \(\gamma = 1.415\) (i.e. the liquid is over \SI{40}{\percent} stiffer under isentropic than under isothermal compression). Therefore, isothermal fits of the Tait equation are a priori not suitable for the simulations at hand.

\begin{figure}[!tb]
\centering
\includegraphics[width=\columnwidth]{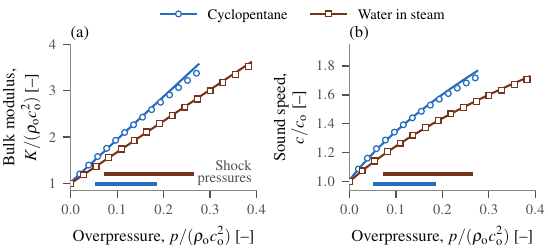}
\caption{The Tait model (lines) fitted to the reference isentropic data (markers), shown as the bulk modulus (a) and the sound speed (b) against overpressure. The horizontal bars mark the range of \(p_{\mathrm{sh}}\) for the CC and WW cases, obtained from \cref{eq:shock}.}\label{fig:law}
\end{figure}

In this work, \cref{eq:tait} is fitted along each fluid's reference isentrope up to twice the water-hammer pressure of the fastest impact, yielding one parameter set per fluid pair (\cref{tab:states} and \cref{fig:law}). The resulting shock speeds \(U_{\mathrm{sh}}\) and shock pressures \(p_{\mathrm{sh}}\) from \cref{eq:shock,eq:tait} agree with the reference equations of state (\cref{tab:cases}) to within \SI{0.3}{\percent}. Moreover, fitting Heymann's linear relation (\(U_{\mathrm{sh}} = c_{\mathrm{o}} + k v_{\mathrm{o}}\))~\cite{heymann_shock_1968} gives \(k \approx 1.9\) for water (consistent with Heymann's value of 2) and \(k \approx 2.7\) for cyclopentane. For the remaining properties, the gas viscosity and thermal conductivity are sampled from CoolProp and fitted as polynomials of temperature along the isentropic reference data, whereas the liquid viscosity, thermal conductivity, specific heat capacity and surface tension are held constant at their undisturbed-state values.

\subsection{Numerical method}\label{sec:setup}

\begin{figure}[b]
\centering
\includegraphics[width=\columnwidth]{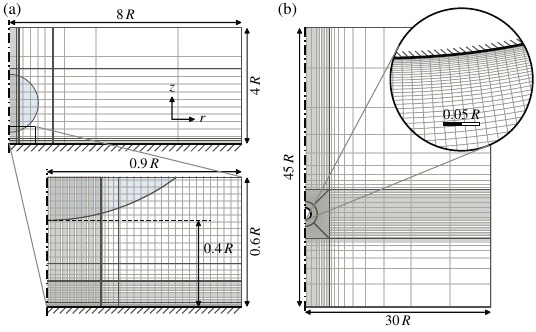}
\caption{Simulation set-up. (a) Mesh topology and initial droplet position. Mesh lines drawn every 32 and 4 elements for the full domain and the inset, respectively. (b) Mesh topology for the precursor simulations. Mesh lines drawn every 4 and 1 elements for the full domain and the inset, respectively.}\label{fig:setup}
\end{figure}

Each case considers a spherical droplet impinging perpendicularly on a rigid wall. Since the problem is symmetric about the impact axis, it is simulated by means of an axisymmetric CFD solver for the compressible laminar Navier--Stokes equations (Ansys Fluent 2023 R2~\cite{ansys_fluent_theory_2023}). The simulation domain, shown in \crefp{fig:setup}{a}, is therefore an axial half-slice \(8\,R\) long in the radial coordinate \(r\) and \(4R\) high in the axial coordinate \(z\), and is scaled according to the droplet size. The two immiscible phases are modelled by means of the explicit VOF method~\cite{hirt_volume_1981}, with no mass transfer between them. Phase change is therefore neglected, as in previous simulation studies of HSLI~\cite{marzbali_high-speed_2020,gonzalez-avila_pressure_2024,sarker_numerical_2026}. Its inclusion in a compressible VOF framework poses considerable modelling and numerical challenges, and the consequences of neglecting it are discussed in \cref{sec:limitations}. The interface is advected with the geometric reconstruction scheme (geo-reconstruct), Fluent's piecewise-linear interface calculation (PLIC) method~\cite{ansys_fluent_theory_2023}, which keeps it sharp. Gravity is considered along the impact axis (\SI{9.81}{\meter\per\second^2}), and surface tension is modelled through the continuum-surface force (CSF) method~\cite{brackbill_continuum_1992} with a constant coefficient and a contact angle of 90\textdegree{} (i.e. zero gradient condition for the liquid volume fraction at the wall), as is common practice at high speeds~\cite{tretola_unveiling_2022}. The boundary conditions are set as a no-slip, rigid, isothermal wall at the temperature of the undisturbed thermodynamic state (\(z=0\)), non-reflecting pressure outlets at \(p_{\mathrm{o}}\) (\(z=4\,R\), \(r=8\,R\)), and an axisymmetry axis (\(r=0\)).

Numerical schemes follow the recommendations of the Fluent user's guide~\cite{ansys_fluent_users_2023} and of Guo et al.~\cite{guo_implementation_2015}, and those used in previous work~\cite{vignolo_cortabarria_eliminating_2026}. Pressure--velocity coupling is solved by means of a coupled scheme, gradients rely on the Green--Gauss node-based method, the PRESTO! scheme is used for pressure, and the QUICK scheme is used for density, momentum and energy. A first-order implicit time discretisation is considered, as it is the only formulation compatible with interface reconstruction in Fluent. This set-up prioritises high-order spatial schemes because of the sharp gradients expected.
The time step \(\Delta t\) is constant in each case and is set so that the acoustic Courant--Friedrichs--Lewy (CFL) number on the smallest cell, \((U_{\mathrm{sh}} + v_{\mathrm{o}})\,\Delta t/\Delta z\), does not exceed 0.5, where \(\Delta z = R/2500\) is the smallest cell length. This gives about \num{10000} to \num{12000} time steps per shock-transit time. Each step is iterated until the scaled residuals fall below \num{e-4} for continuity, \num{e-5} for velocity and \num{e-7} for energy, with a cap of 50 iterations. Although the cap is reached in some time steps, in which the continuity residual typically ends within a factor of five of its threshold, doubling the cap in a test case changes the integrated wall loads by less than \SI{0.01}{\percent}.

The simulation mesh is designed for the case (excluding literature comparison) with the lowest \(\mathrm{Ma}_{\mathrm{sh}}\) (CC, \SI{50}{\meter\per\second}), which has the shortest early impact stage (\cref{eq:ta}). At shock detachment (\(t=t_{\mathrm{a}}\)) the contact radius is \(r_{\mathrm{a}} = \mathrm{Ma}_{\mathrm{sh}} R\) and the droplet has advanced a distance \(v_{\mathrm{o}} t_{\mathrm{a}} \approx \mathrm{Ma}_{\mathrm{sh}}^{2} {R}/{2}\) towards the wall since the impact. The case with the lowest \(\mathrm{Ma}_{\mathrm{sh}}\) is therefore the most demanding for resolving the early impact stages, and so the mesh is designed with 20 radial cells over the contact radius at shock detachment and a vertical resolution of \({v_{\mathrm{o}} t_{\mathrm{a}}}/{2}\) next to the wall. Cases with higher \(\mathrm{Ma}_{\mathrm{sh}}\) attain higher relative resolutions of these design distances when the mesh is scaled by \(R\). The resulting design is a banded, structured, orthogonal grid with 440 cells in the axial direction and 397 in the radial direction (\num{174680} in total), as detailed in \cref{tab:mesh} and shown in \crefp{fig:setup}{a}.
\begin{table}[!t]
\caption{Axial and radial discretisation of the impact mesh, scaled by the droplet radius \(R\).}\label{tab:mesh}
\centering\footnotesize
\begin{tabular*}{\columnwidth}{@{\extracolsep{\fill}}l S[table-format=3.0] r@{\extracolsep{0pt}\,--\,}l!{\extracolsep{\fill}} S[table-format=1.3]@{}}
\toprule
Band & {Cells} & \multicolumn{2}{c}{Cell size} & {Growth ratio} \\
\midrule
\(0.00 \le z/R \le 0.02\) & 20 & \(R/2500\) & \(R/500\) & 1.088 \\
\(0.02 \le z/R \le 0.12\) & 50 & \multicolumn{2}{c}{\(R/500\)} & 1 \\
\(0.12 \le z/R \le 0.20\) & 18 & \(R/500\) & \(R/125\) & 1.085 \\
\(0.20 \le z/R \le 2.60\) & 300 & \multicolumn{2}{c}{\(R/125\)} & 1 \\
\(2.60 \le z/R \le 4.00\) & 52 & \(R/125\) & \(R/16\) & 1.042 \\
\midrule
\(0.00 \le r/R \le 0.25\) & 125 & \multicolumn{2}{c}{\(R/500\)} & 1 \\
\(0.25 \le r/R \le 0.33\) & 18 & \(R/500\) & \(R/125\) & 1.085 \\
\(0.33 \le r/R \le 1.50\) & 146 & \multicolumn{2}{c}{\(R/125\)} & 1 \\
\(1.50 \le r/R \le 8.00\) & 108 & \(R/125\) & \(R/5\) & 1.031 \\
\bottomrule
\end{tabular*}
\end{table}

The domain is initialised following the method of Vignolo Cortabarría et al.~\cite{vignolo_cortabarria_eliminating_2026}, where consistent initial conditions outside the droplet were shown to avoid spurious initialisation shocks, which can contaminate the results with unphysical features and impair convergence. The droplet starts with its centre \(1.4\,R\) above the wall, moving at \(v_{\mathrm{o}}\). The pressure, velocity and temperature fields of the surrounding gas are obtained from a steady precursor axisymmetric simulation of the flow around a rigid sphere, solved in a frame of reference of the droplet, and results are interpolated onto the impact mesh after applying a Galilean transformation. The laminar compressible Navier--Stokes equations are solved for gas Reynolds numbers below 270 (based on the gas properties and the droplet diameter), while the Reynolds-averaged Navier--Stokes (RANS) equations are otherwise used to account for an unstable wake~\cite{johnson_flow_1999}. The \(k\)--\(\omega\) shear-stress transport (SST) eddy-viscosity model is used for the RANS cases. All precursors are solved using a body-fitted structured mesh scaled according to \(R\) as shown in \crefp{fig:setup}{b}. The results produce drag coefficients consistent with the empirical sphere-drag correlations of Morsi and Alexander~\cite{morsi_investigation_1972} and Loth et al.~\cite{loth_supersonic_2021}. For the main impact simulations, the pressure inside the droplet is interpolated linearly across the radial direction, blending from the interface precursor pressure (with the Young--Laplace capillary jump \(2\,\sigma/R\) added) to the interface mean imposed at the centre.

\section{Verification and assessment}\label{sec:verification}

Direct measurements of the wall pressure under single droplets at the sizes and impact speeds considered here are not available~\cite{tretola_unveiling_2022}. The model is therefore verified through a convergence study and assessed against theory and previous simulations.

\subsection{Numerical convergence study}\label{sec:grid}

A convergence study is conducted in both space and time for four conditions with droplets of \SI{100}{\micro\meter}: the CC case at \SI{50}{\meter\per\second} (the design case of the mesh) and the three fluid pairs at \SI{100}{\meter\per\second} (the common impact condition). Starting from the baseline set-up presented in \cref{sec:setup}, herein mesh M1 (\num{174680} cells) with time step \(\Delta t\), temporal convergence is assessed by repeating the CC and WA cases at \SI{100}{\meter\per\second} with time steps of \(\Delta t / 3\) and \(3\,\Delta t\). Combined spatiotemporal convergence is then assessed by refining M1 uniformly in every direction by \(\sqrt{2}\) and by 2, yielding meshes M2 (\num{348942} cells) and M3 (\num{698720} cells). The time step on each mesh follows from the same acoustic CFL condition, which gives approximately \(\Delta t/\sqrt{2}\) and \(\Delta t/2\).

\begin{figure}[!tb]
\centering
\includegraphics[width=\columnwidth]{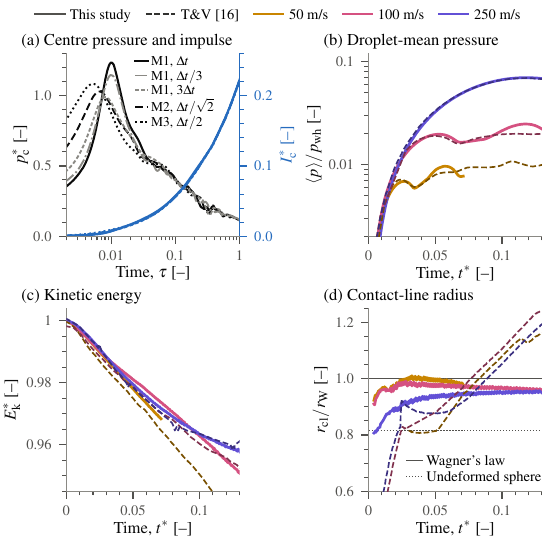}
\caption{Verification and assessment. (a) Temporal and spatiotemporal convergence of the centre pressure and cumulative centre impulse for the CC case (\SI{100}{\micro\meter}, \SI{100}{\meter\per\second}). (b)--(d) Comparison of WA cases (\SI{200}{\micro\meter}) with Tretola and Vogiatzaki~\cite{tretola_unveiling_2022}.}\label{fig:comparison}
\end{figure}

\Crefp{fig:comparison}{a} shows the temporal and spatiotemporal convergence for the CC case (\SI{100}{\micro\meter}, \SI{100}{\meter\per\second}) in terms of the normalised centre pressure \(p_{\mathrm{c}}^*\) (left axis) and cumulative centre impulse \(I_{\mathrm{c}}^*\) (right axis) over the analysis window. Although the early pressure peak (\(\tau \lesssim 0.02\)) exhibits noticeable sensitivity to both time-step and grid refinement, all five curves collapse closely thereafter, and the cumulative centre impulse curves are virtually indistinguishable across the window. This early transient is visually magnified by the logarithmic time axis yet spans only about \SI{2}{\percent} of the analysis window. Consequently, the sensitivity of the initial peak has a negligible effect on the time-integrated loading metrics (such as \(I_{\mathrm{c}}\) and \(\overline{p}_{\mathrm{c}}\)). Quantitatively, reducing the time step to \(\Delta t / 3\) on M1 changes the impulses over the window by at most \SI{0.5}{\percent} and the kinetic energy by less than \SI{0.1}{\percent} for both the CC and WA cases.

To complement the time histories of the \SI{100}{\meter\per\second} CC case, \cref{tab:grid} summarises the mesh-refinement changes across all four test conditions for both local and global metrics. Between successive refinements, first wetting (measured from initialisation at a fixed area threshold) shifts by less than \SI{0.8}{\percent} of \(T\), and local wall impulses up to \(0.20\,R\) change by less than \SI{1}{\percent}, staying within \SI{1.2}{\percent} between M1 and M3. Because these changes are not monotonic, no observed order of convergence or grid-convergence index~\cite{celik_procedure_2008} is computed. Instead, the largest difference between M1 and M3 is taken as the convergence uncertainty, yielding \SI{1.0}{\percent} for the centre impulse. The total wall impulse increases more per refinement (\SIrange{0.8}{3.3}{\percent}) with a slow monotonic reduction, while \(r_{\mathrm{cl}}\) (at \(t^* = 0.01\), just before leaving the finest radial band) and \(E_{\mathrm{k}}\) at \(t = T\) show good convergence. Based on these results, all cases in \cref{sec:results} are run with mesh M1 and time step \(\Delta t\).
\begin{table}[t]
\caption{Change per mesh level, M1 to M2 / M2 to M3, for \SI{100}{\micro\meter} droplets. Impulses considered for \(0\leq\tau\leq1\).}\label{tab:grid}
\centering\footnotesize\setlength{\tabcolsep}{2pt}
\newcommand{\hd}[1]{\multicolumn{2}{c}{\makebox[0pt]{#1}}}%
\newcommand{\hdlast}[1]{\multicolumn{2}{c@{\hspace{6pt}}}{\makebox[0pt]{#1}}}%
\begin{tabular*}{\columnwidth}{@{\extracolsep{\fill}}lS[table-format=+1.1,retain-explicit-plus]@{\extracolsep{0pt}\,/\,}S[table-format=+1.1,retain-explicit-plus]@{\extracolsep{\fill}}S[table-format=+1.1,retain-explicit-plus]@{\extracolsep{0pt}\,/\,}S[table-format=+1.1,retain-explicit-plus]@{\extracolsep{\fill}}S[table-format=+1.1,retain-explicit-plus]@{\extracolsep{0pt}\,/\,}S[table-format=+1.1,retain-explicit-plus]@{\extracolsep{\fill}}S[table-format=+1.1,retain-explicit-plus]@{\extracolsep{0pt}\,/\,}S[table-format=+1.1,retain-explicit-plus]@{\hspace{6pt}}}
\toprule
Change [\si{\percent}] & \hd{CC, \SI{50}{\meter\per\second}} & \hd{WA, \SI{100}{\meter\per\second}} & \hd{CC, \SI{100}{\meter\per\second}} & \hdlast{WW, \SI{100}{\meter\per\second}} \\
\midrule
First wetting\textsuperscript{\(\dagger\)} & +0.6 & +0.6 & +0.5 & +0.3 & -0.1 & 0.0 & +0.2 & +0.2 \\
Impulse at centre & +0.1 & -0.3 & +0.3 & -0.7 & -0.4 & -0.7 & +0.2 & -0.1 \\
Impulse at \(0.05\,R\) & +0.2 & -0.1 & +0.5 & -0.7 & -0.2 & -0.3 & 0.0 & +0.3 \\
Impulse at \(0.10\,R\) & +0.9 & -0.2 & +0.6 & +0.5 & -0.4 & -0.3 & 0.0 & -0.2 \\
Impulse at \(0.20\,R\) & +0.5 & +0.7 & +0.3 & -0.1 & 0.0 & 0.0 & +0.1 & -0.1 \\
Wall impulse & +3.3 & +2.5 & +2.4 & +1.5 & +1.1 & +0.8 & +1.8 & +0.9 \\
\(r_{\mathrm{cl}}\) at \(t^* = 0.01\) & +1.6 & +1.5 & +1.2 & +0.3 & +0.3 & -0.5 & +0.3 & +0.3 \\
\(E_{\mathrm{k}}\) at \(\tau = 1\) & 0.0 & 0.0 & 0.0 & 0.0 & +0.1 & +0.1 & -0.1 & +0.1 \\
\bottomrule
\end{tabular*}
\par\vspace{3pt}\begin{minipage}{\columnwidth}\footnotesize\raggedright\textsuperscript{\(\dagger\)}Shift in per cent of \(T\).\end{minipage}
\end{table}

\subsection{Comparison with theory and literature}\label{sec:comparison}

Three WA cases (\SI{200}{\micro\meter} at 50, 100 and \SI{250}{\meter\per\second}) are compared with the simulations of Tretola and Vogiatzaki~\cite{tretola_unveiling_2022}, and the spreading of the contact line with the analytical laws of \cref{sec:times}. The results are shown in \crefp{fig:comparison}{b--d}.

The droplet-mean pressure \(\langle p\rangle\) and the kinetic energy of the droplet are compared in \crefp{fig:comparison}{b, c}. Pressures are normalised by \(p_{\mathrm{wh}}\), as done by Tretola and Vogiatzaki~\cite{tretola_unveiling_2022}. Results show good agreement. Over the common time range, the time integral of \(\langle p\rangle\) agrees with theirs to within about 5\,\si{\percent} at the three speeds. The kinetic energy at \(t=T\) agrees to within about 0.3\,\si{\percent}.

Spreading is analysed normalising by Wagner's law (\crefp{fig:comparison}{d}). In contrast to these global quantities, the normalised contact-line radius differs markedly from that presented by Tretola and Vogiatzaki~\cite{tretola_unveiling_2022}, which rises almost linearly above Wagner's law in the later stages of the impact and, for the two higher speeds, lies well below both analytical laws at early times. At late times, a potential contributing factor is the lower spatial resolution used in that study (\SI{1}{\micro\meter}, against \SI{0.04}{\micro\meter} here), which is unable to vertically discern between the contact radius and the radius at the tip of the lamella. The simulations in this work show that both differ and the lamella advances ahead of the contact line without touching the wall. During the attached stage, the contact area should evolve as that of an undeformed sphere, with a normalised radius of \(\sqrt{2/3}\approx0.82\). This is consistent with the three comparison cases, where at \(t^* = \num{e-3}\) the ratio \(r_{\mathrm{cl}}/r_{\mathrm{W}}\) is in the range 0.79 to 0.84. Later on, the contact-line radius rises towards Wagner's law, reaching 0.96 to 0.97 at \(t^* = 0.01\) for the two lower speeds, and 0.84 at \SI{250}{\meter\per\second}. From \(t^* = 0.05\) onwards it stays up to about 7\,\si{\percent} below the law. Similar results are obtained for the other simulation cases, with the contact line within about \SI{7}{\percent} of Wagner's law on average over \(0.05\leq t^*\leq0.1\). The present results therefore follow the analytical law more closely than those of Tretola and Vogiatzaki~\cite{tretola_unveiling_2022}, particularly in the later stages of the impact. Together with the agreement in the global quantities, this supports the use of the present set-up for analysing the force on the wall (\cref{sec:transfer}), which depends on the wetted area.

\section{Results and discussion}\label{sec:results}

This section examines the main results. The fluid pairs are compared at a common impact condition, the wall loads are correlated across all simulation cases, and the implications for erosion in cyclopentane turbines are assessed. Finally, the main modelling assumptions and their applicability are discussed.

\begin{table}[!t]
\caption{Comparison of fluid pairs for \SI{100}{\micro\meter} droplets at \SI{100}{\meter\per\second}.}\label{tab:fluids}
\centering\footnotesize
\begin{tabular*}{\columnwidth}{@{\extracolsep{\fill}}l c c c S[table-format=1.2] S[table-format=1.2]@{}}
\toprule
 & \multicolumn{3}{c}{Fluid pair} & \multicolumn{2}{c}{Ratio {[}--{]}} \\
\cmidrule(lr){2-4}\cmidrule(l){5-6}
 & CC & WW & WA & {CC/WW} & {WA/WW} \\
\midrule
\(p_{\mathrm{sh}}\) {[}\si{\mega\pascal}{]} & 97.7 & 171.6 & 168.1 & 0.57 & 0.98 \\
\(T\) {[}\si{\nano\second}{]} & 73.5 & 57.5 & 59.3 & 1.28 & 1.03 \\
\(\mathrm{Ma}_{\mathrm{sh}}\) {[}--{]} & 0.074 & 0.057 & 0.059 & 1.28 & 1.03 \\
\midrule\addlinespace[2pt]
\(\overline{p}_{\mathrm{c}}\) {[}\si{\mega\pascal}{]} & 21.7 & 34.2 & 34.1 & 0.64 & 1.00 \\
\(\overline{p}_{\mathrm{c}}^*\) {[}--{]} & 0.223 & 0.199 & 0.203 & 1.12 & 1.02 \\
\(I_{\mathrm{c}}\) {[}\si{\pascal\second}{]} & 1.60 & 1.96 & 2.02 & 0.81 & 1.03 \\
\(t_{50}\) {[}\si{\nano\second}{]} & 20.8 & 15.6 & 16.5 & 1.33 & 1.06 \\
\bottomrule
\end{tabular*}
\end{table}

\subsection{Analysis at a common impact condition}\label{sec:common}

\begin{figure}[t]
\centering
\includegraphics[width=\columnwidth]{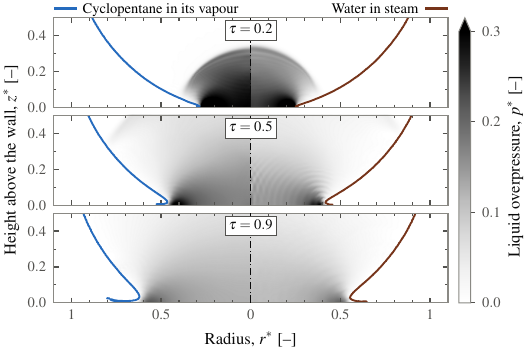}
\caption{Normalised comparison of the \SI{100}{\micro\meter} and \SI{100}{\meter\per\second} CC (left) and WW (right) impact cases.}\label{fig:stages}
\end{figure}

\Cref{fig:stages} shows a normalised comparison of the wetting process and pressure evolution for the CC and WW cases at a common impact condition (\SI{100}{\micro\meter}, \SI{100}{\meter\per\second}). Both fluids follow the same sequence of impact stages and, at equal shock-transit normalised times, exhibit similar pressure-field patterns. However, the CC case shows higher normalised pressures and, up to \(\tau=0.5\), 12\,\si{\percent} larger spreading. The larger spreading is consistent with Wagner's law, which scales with \(\sqrt{\mathrm{Ma}_{\mathrm{sh}}}\) when expressed in terms of \(\tau\). For the cases shown, \(\sqrt{\mathrm{Ma}_{\mathrm{sh}}}\) is \SI{13}{\percent} larger for cyclopentane. By \(\tau = 0.9\), lateral jetting is evident in both fluids, with a thin lamella advancing ahead of the contact line without touching the wall (as discussed in \cref{sec:comparison}). Compared with the shorter, flatter lamella in the WW case, the CC lamella extends further and lifts higher above the wall. This difference is consistent with the balance between aerodynamic gas lift and capillary retraction described by Riboux and Gordillo~\cite{riboux_experiments_2014}, as cyclopentane features a lower surface tension than water and a vapour 26 times denser (\cref{tab:states}).

A quantitative comparison of the fluid pairs at the common impact condition is presented in \cref{tab:fluids}. Although steam and air differ twelvefold in density, differences in key metrics between the WA and WW cases are shown to be small, so only the comparison between the CC and WW cases is considered. At equal size and speed the cyclopentane droplet loads the wall centre at 0.64 of the mean pressure of water. Nonetheless, the proportion does not follow the 0.51 ratio of acoustic impedances (\(\rho_{\mathrm{o}}c_{\mathrm{o}}\)) suggested by \cref{eq:wh}, or the 0.57 ratio of shock impedances (\(\rho_{\mathrm{o}}U_{\mathrm{sh}}\)) suggested by \cref{eq:shock}. In \cref{sec:transfer} the difference will be shown to be explainable as a function of \(\mathrm{Ma}_{\mathrm{sh}}\). In terms of the total centre impulse over the analysis window, the ratio between the CC and WW cases increases to 0.81 due to cyclopentane's lower shock speeds and longer shock-transit time. Additionally, the time at which half the total centre impulse is delivered, \(t_{50}\), is larger for the CC case than for the water counterparts. In general terms, cyclopentane droplets produce longer-lasting and lower-pressure loads than water droplets at the same impact condition.

\begin{figure}[t]
\centering
\includegraphics[width=\columnwidth]{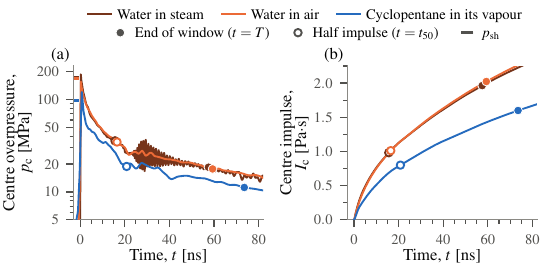}
\caption{Comparison of fluid pairs for \SI{100}{\micro\meter} droplets at \SI{100}{\meter\per\second}. (a) Time evolution of centre overpressure. The bars on the pressure axis depict \(p_{\mathrm{sh}}\). (b) Cumulative centre impulse.}\label{fig:fluids}
\end{figure}

\Cref{fig:fluids} depicts the time evolution of the centre overpressure and cumulative centre impulse for all three fluid pairs. In \crefp{fig:fluids}{a}, \(p_{\mathrm{c}}\) rises sharply upon impact to a peak near \(p_{\mathrm{sh}}\) and then decays rapidly as lateral release waves reach the axis. The WA and WW curves nearly coincide throughout the window, visually confirming that the twelvefold difference in gas density has little effect on centre loading, whereas the CC curve remains lower. Between about \SI{22}{\nano\second} and \SI{40}{\nano\second}, the WW curve exhibits pronounced oscillations at \SIrange{0.5}{1.2}{\giga\hertz} with a root-mean-square (RMS) amplitude of 15\,\si{\percent} of the local mean, compared with about 1\,\si{\percent} for CC and WA. An acoustic wave travelling inwards from the contact line is identified, and its frequency matches that of the interface as it crosses wall cells. Spatiotemporal refinement reduces the amplitude from 15\,\si{\percent} on M1 to 2\,\si{\percent} and 0.9\,\si{\percent} on M2 and M3, respectively. Since filtering the oscillation out changes \(\overline{p}_{\mathrm{c}}\) and \(I_{\mathrm{c}}\) by less than 0.01\,\si{\percent}, it is concluded to be a numerical artefact of little consequence for the presented analysis, and the curves remain unfiltered. \Crefp{fig:fluids}{b} shows how the pressure histories translate into cumulative centre impulse. The WA and WW curves again overlap and reach about \SI{2.0}{\pascal\second} at the end of their windows, whereas the CC curve rises more slowly, reaches half its impulse (\(t_{50}\)) later, and totals \SI{1.60}{\pascal\second} over its longer shock-transit time \(T\).

\subsection{Correlation across fluids}\label{sec:transfer}

\begin{figure*}[!t]
\centering
\includegraphics[width=\textwidth]{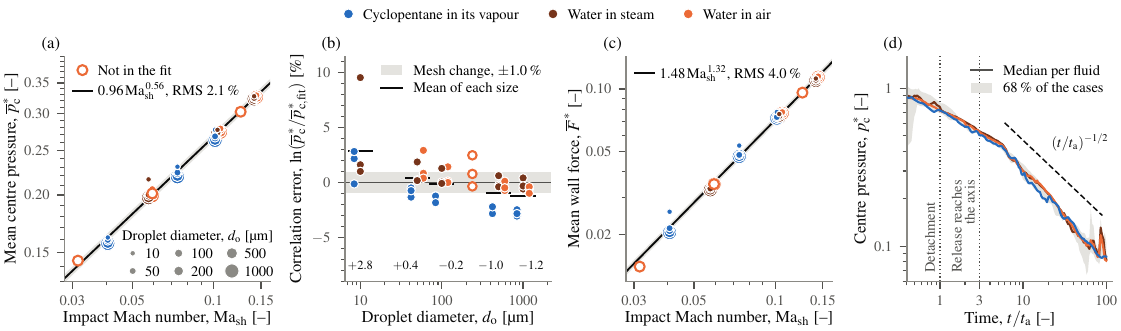}
\caption{Correlations for all fluid pairs. (a) Normalised mean centre pressure against the impact Mach number, and \cref{eq:fit}. (b) Logarithmic correlation error of (a) against droplet diameter. Horizontal bars represent the mean of each size group. (c) Normalised mean wall force against the impact Mach number, and \cref{eq:force}. (d) Normalised centre pressure against \(t/t_{\mathrm{a}}\).}\label{fig:transfer}
\end{figure*}

Transferring existing knowledge of water HSLI to other working fluids requires scaling laws that hold across different fluid properties. Across all simulated cases, impacts with similar \(\mathrm{Ma}_{\mathrm{sh}}\) yield similar normalised mean centre pressures. For example, for \SI{100}{\micro\meter} droplets, the CC \SI{150}{\meter\per\second} impact (\(\mathrm{Ma}_{\mathrm{sh}}\approx0.101\)) produces \(\overline{p}_{\mathrm{c}}^* = 0.266\), while the WW (\(\mathrm{Ma}_{\mathrm{sh}}\approx0.103\)) and WA (\(\mathrm{Ma}_{\mathrm{sh}}\approx0.106\)) \SI{200}{\meter\per\second} impacts yield 0.272 and 0.277, respectively. Plotting \(\overline{p}_{\mathrm{c}}^*\) as a function of \(\mathrm{Ma}_{\mathrm{sh}}\) generalises this observation, as shown in \crefp{fig:transfer}{a}. On a logarithmic scale, all simulation cases collapse onto a straight line, yielding the correlation
\begin{equation}
\overline{p}_{\mathrm{c}}^* = 0.96\,\mathrm{Ma}_{\mathrm{sh}}^{\,0.56},
\label{eq:fit}
\end{equation}
valid for \(0.041 \leq \mathrm{Ma}_{\mathrm{sh}} \leq 0.144\), with an RMS scatter of 2.1\,\si{\percent} over the 42 cases. The correlation depends on the fluid only through its undisturbed density and shock speed, which are contained in the pressure scale \(p_{\mathrm{sh}}\) and the definition of \(\mathrm{Ma}_{\mathrm{sh}}\).

\Crefp{fig:transfer}{b} shows the correlation error of \cref{eq:fit} across fluid pairs and droplet diameters. Mean offsets are \(-\)1.2, \(+\)1.0 and \(+\)0.2\,\si{\percent} for CC, WW and WA, respectively, and the largest single-case departure is 10\,\si{\percent} for the \SI{10}{\micro\meter} WW case at \SI{100}{\meter\per\second}; excluding this case reduces the RMS scatter to \SI{1.4}{\percent} and the largest departure to \SI{3.4}{\percent}. The mean error decreases with droplet size, from \(+\)2.8\,\si{\percent} at \SI{10}{\micro\meter} to \(-\)1.2\,\si{\percent} at \SI{1}{\milli\meter}. Since the Reynolds and Weber numbers both increase with droplet diameter, the simulation matrix alone (see \cref{tab:cases}) cannot distinguish viscous from capillary effects. Surface tension is nonetheless a contributing factor, as repeating the \SI{10}{\micro\meter}, \SI{50}{\meter\per\second} CC case without surface tension lowers the mean centre pressure by about 4\,\si{\percent}.

The proposed equation is in good agreement (within about 2.5\,\si{\percent}) with the three literature-comparison cases, which are not used for its derivation. Furthermore, fluid-specific fits show good agreement with other fluids. For example, fitting the correlation to only the 27 water cases yields \(0.92\,\mathrm{Ma}_{\mathrm{sh}}^{\,0.53}\), which predicts the 15 cyclopentane cases with a mean error of \(-\)2.7\,\si{\percent} and an RMS of 3.4\,\si{\percent}. It is also observed that the exponent of the fit changes little with the selected averaging window. For example, over \(0\leq t \leq 0.5\,T\) the exponent is 0.53. The prefactor does however depend on the averaging window. Similar power-law correlations hold for the mean pressure at other radial positions on the wall. At \(r/R = 0.05\), 0.10 and 0.20, the fit exponents are 0.55, 0.57 and 0.62, with RMS scatters of \SIrange{1.5}{2.0}{\percent}.

Since the wetted area as a function of \(\tau\) also scales with \(\mathrm{Ma}_{\mathrm{sh}}\) (\cref{sec:common}), the normalised mean wall force (\(\overline{F}^*\)) is expected to follow a similar power law. As confirmed in \crefp{fig:transfer}{c}, the data collapse well onto
\begin{equation}
    \overline{F}^* = 1.48\,\mathrm{Ma}_{\mathrm{sh}}^{\,1.32},
    \label{eq:force}
\end{equation}
with an RMS scatter of 4.0\,\si{\percent}.

All simulations are also consistent with the theory given in \cref{sec:liquids} for the decay of the centre pressure once the lateral release waves reach the axis (\(t\geq3\,t_{\mathrm{a}}\)), expressed in normalised terms as
\begin{equation}
p_{\mathrm{c}}^* = \frac{\sqrt{6}}{\pi}\left(\frac{t}{t_{\mathrm{a}}}\right)^{-1/2} + \frac{\mathrm{Ma}_{\mathrm{sh}}}{2}.
\label{eq:theory}
\end{equation}
This is shown in \crefp{fig:transfer}{d}, where from \(3\,t_{\mathrm{a}}\) onwards the normalised centre pressure decays as \(t^{-\nicefrac{1}{2}}\). Over this range, the computed pressure follows \cref{eq:theory} closely, with a median ratio between the two of 1.01. Averaging \cref{eq:theory} over \(0\leq t \leq T\) and using \(T/t_{\mathrm{a}} \approx 4/\mathrm{Ma}_{\mathrm{sh}}\) yields
\begin{equation}
\overline{p}_{\mathrm{c}}^* = \frac{\sqrt{6}}{\pi}\,\mathrm{Ma}_{\mathrm{sh}}^{\,1/2} + \frac{\mathrm{Ma}_{\mathrm{sh}}}{2},
\label{eq:theorymean}
\end{equation}
which is independent of droplet size.
Over the range of \(\mathrm{Ma}_{\mathrm{sh}}\) considered, \cref{eq:fit} lies about 10\,\si{\percent} below \cref{eq:theorymean}. The nearly constant relative difference suggests that the incompressible decay captures the dependence of the correlation on \(\mathrm{Ma}_{\mathrm{sh}}\), but not its absolute magnitude. This systematic offset is consistent with the incompressible model overestimating the centre pressure, particularly at the earliest times, where \cref{eq:theory} diverges, and towards the end of the time window considered.

\subsection{Consequences for erosion in a cyclopentane turbine}\label{sec:turbine}

Previous studies have identified similarities between LIE and fatigue damage~\cite{marzbali_liquidsolid_2023}. In particular, the onset of erosion is often described by means of a threshold impact speed~\cite{kennedy_damage_2000}, analogous to fatigue endurance limits for some metals~\cite{totten_liquid_2017,ibrahim_prediction_2022}. For impact speeds under LIE thresholds (which depend on the target material and the droplet size), no erosion is observed. These limits have been derived almost exclusively for water. For water droplets of \SI{460}{\micro\meter} on blade alloys, the lowest threshold reported is \SI{155}{\meter\per\second}, for the aluminium alloy 7075-T6, against 220 and \SI{230}{\meter\per\second} for Ti-6Al-4V and the stainless steel 17-4~PH~\cite{ibrahim_prediction_2022}.

As a working hypothesis, LIE thresholds are assumed to depend on speed only through the surface loading of the target and not on the characteristics of the fluid itself. In other words, two fluids that load the target in the same way should both either produce erosion or not. As a first approach, it is therefore possible to select a candidate loading metric, express it in terms of the impact speed and the fluid properties, and equate the expressions evaluated for water and another fluid (for the same droplet size where applicable) to obtain scaled threshold speeds. It is not obvious which (if any) metric is appropriate for this purpose. Here, a preliminary analysis is presented in terms of \(p_{\mathrm{sh}}\), \(\overline{p}_{\mathrm{c}}\), \(I_{\mathrm{c}}\) and \(\overline{F}\), evaluated from \cref{eq:shock,eq:fit,eq:force}.

\begin{figure}[t]
\centering
\includegraphics[width=0.97\columnwidth]{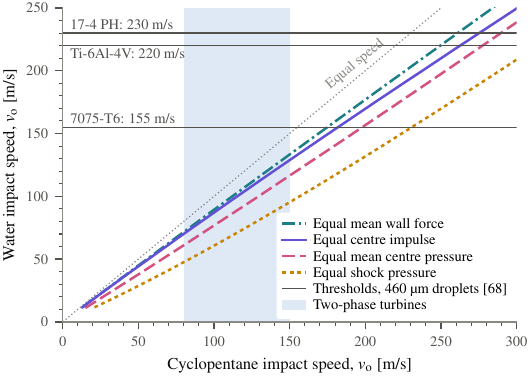}
\caption{Equivalent impact speeds of cyclopentane and water droplets derived from four loading metrics.}\label{fig:application}
\end{figure}

\Cref{fig:application} summarises the equivalent impact speeds between water (at \SI{298}{\kelvin}) and cyclopentane obtained by equating each metric, alongside the reference water erosion thresholds and the speed range expected in two-phase turbines (\cref{sec:runs}). Over this \SIrange{80}{150}{\meter\per\second} range, cyclopentane impacts correspond to equivalent water speeds of \SIrange{47.5}{95.2}{\meter\per\second} for shock pressure, \SIrange{61.0}{116.4}{\meter\per\second} for mean centre pressure, \SIrange{70.1}{128.8}{\meter\per\second} for centre impulse and \SIrange{71.6}{133.3}{\meter\per\second} for mean wall force. All four metrics therefore yield equivalent water speeds below the lowest erosion threshold, which is first reached at a cyclopentane impact speed of \SI{175}{\meter\per\second} for the mean wall force (the most restrictive metric). Furthermore, this comparison is conservative with respect to droplet size, since the thresholds have been reported to decrease as droplet size grows and they were determined for droplets of \SI{460}{\micro\meter}~\cite{kennedy_damage_2000,ibrahim_prediction_2022}, while the droplet size in two-phase turbines is estimated here to range from \SIrange{2}{150}{\micro\meter}. These results suggest that, provided erosion onset is governed by one of these loading metrics, LIE may not be a limiting factor for two-phase turbines using cyclopentane.

\subsection{Modelling assumptions and applicability}\label{sec:limitations}

Four main assumptions limit the scope of this work. Firstly, the thermodynamic models are simple, with a barotropic liquid and a perfect gas. Secondly, phase change phenomena are neglected, which includes (i) mass transfer at the droplet interface, (ii) potential condensation of the vapour that is trapped and compressed under the droplet, and (iii) cavitation due to the focusing of rarefaction waves. The main effect of (i) would be a slight change in the size and shape of the droplet, comparable to the idealisation of a perfectly spherical droplet. In turn, (ii) could affect wall loading, but the three fluid pairs collapse onto a single correlation despite a 26-fold difference in gas density, suggesting that the time-integrated wall loads are only weakly sensitive to the properties of the gas phase. Finally, while (iii) can introduce a second loading event on the solid~\cite{field_cavitation_2012,hao_hydrodynamic_2026}, simulations for water~\cite{hao_hydrodynamic_2026} show that its wall pressures remain well below the water-hammer pressure, so the compressive stage analysed here carries the main load. Extending the analysis beyond \(t = T\) nonetheless requires a cavitation model, and whether cavitation alters the equivalence between fluids remains open.

Thirdly, only isolated droplet impacts at normal incidence on a dry and rigid wall have been considered. In practice, departures from these conditions can affect the results: high liquid contents can produce wall films that cushion the impacts~\cite{marzbali_high-speed_2020}, and compliant walls reduce the shock pressure~\cite{heymann_shock_1968,field_effects_1989}. Both effects, however, lower the load on the wall, so the present results are conservative in this respect.

Finally, the analysis presented in \cref{sec:turbine} rests on the assumption that equal loads yield equal damage thresholds irrespective of the fluid. This is consistent with the experiments of Rochester and Brunton~\cite{rochester_influence_1974} for the first stage of erosion. However, those experiments also show a dependence on liquid viscosity at every stage, which has not been considered in the present analysis. Furthermore, even for early erosion stages it is not yet settled which measure of the loading governs LIE damage. For example, interlaboratory test data did not clearly favour the impact pressure over the kinetic energy of the impact~\cite{heymann_conclusions_1979}, even if common incubation models rely on the water-hammer pressure~\cite{hoksbergen_springer_2022,slot_fatiguebased_2021}.

\section{Conclusions}\label{sec:conclusions}

Compressible volume-of-fluid simulations of high-speed droplet impacts on a rigid wall have been presented for cyclopentane in its own vapour and for water in steam and in air. A total of 42 cases were considered, with droplet diameters from \SI{10}{\micro\meter} to \SI{1}{\milli\meter} and impact speeds from \SIrange{50}{300}{\meter\per\second}. The model was verified through a mesh and time-step convergence study and assessed against theory and previous simulations. The wall load was analysed over the compressive stage up to the shock-transit time (\(0 \le t \le T\)), yielding the following conclusions.

\begin{enumerate}
\def\labelenumi{\arabic{enumi}.}
\tightlist
\item
  \textbf{\textit{Mach-number scaling across fluids.}} The mean centre pressure of all cases, normalised by the shock pressure, collapses onto a single power law in the impact Mach number, \(\overline{p}_{\mathrm{c}}^* = 0.96\,\mathrm{Ma}_{\mathrm{sh}}^{\,0.56}\), with an RMS scatter of 2.1\,\si{\percent}. The normalised mean wall force follows a similar power law, \(\overline{F}^* = 1.48\,\mathrm{Ma}_{\mathrm{sh}}^{\,1.32}\), with an RMS scatter of 4.0\,\si{\percent}. Both correlations depend on the fluid only through its undisturbed density and shock speed. For the centre pressure, the dependence on \(\mathrm{Ma}_{\mathrm{sh}}\) is compatible with the incompressible decay, with the correlation lying about 10\,\si{\percent} below its average over the window. The results extend Heymann's analysis of the first impact instants~\cite{heymann_high-speed_1969} to the whole analysis window, across three fluid pairs and two orders of magnitude of droplet size.
\item
  \textbf{\textit{Loading at equal impact conditions.}} For a \SI{100}{\micro\meter} droplet impacting at \SI{100}{\meter\per\second}, cyclopentane loads the wall centre at 0.64 of the mean pressure of water over a 28\,\si{\percent} longer shock-transit time, resulting in 0.81 of the centre impulse. The pressure ratio follows neither the ratio of acoustic impedances (0.51) nor that of shock impedances (0.57), as explained by the correlation, since cyclopentane has a higher impact Mach number at equal speed.
\item
  \textbf{\textit{Erosion risk in two-phase turbines.}} Over the speed range expected in flashing two-phase turbines (\SIrange{80}{150}{\meter\per\second}), cyclopentane impacts produce the same loads as water impacts at lower speeds (\SIrange{47.5}{133.3}{\meter\per\second}, depending on the loading metric). These estimates indicate that impacts in two-phase turbines using cyclopentane remain below the water-derived liquid impingement erosion thresholds of the reference blade alloys. Under the working hypothesis that equal surface loads yield equal damage thresholds, and within the modelling assumptions, liquid impingement erosion may not be a limiting factor for two-phase expansion in cyclopentane turbines.
\end{enumerate}

This work is a first step towards transferring knowledge of liquid impingement erosion in water to other working fluids. To the best of the authors' knowledge, it presents the first high-speed liquid-impingement simulations for an organic working fluid. Future work should include models of cavitation and condensation to extend the analysis beyond \(T\), and a compliant wall carrying a liquid film. Ultimately, erosion tests with organic fluids are needed to test the hypothesis of equal loading.

\section*{Acknowledgments}

The research presented in this paper has received funding from the European Union’s research and innovation programme Horizon Europe (HORIZON) under the Marie Skłodowska-Curie Actions Doctoral Networks (MSCA-DN) grant agreement no. 101120366 (Project: Training42Phase) and under grant agreement no. 101192974 (Project: EMPOWER). This work was also supported by the Engineering and Physical Sciences Research Council (grant number EP/Y03158X/1). The financial support is gratefully acknowledged. The simulations were run on the high-performance computing facilities of the Imperial College Research Computing Service (DOI: 10.14469/hpc/2232).

\appendix


\begin{thebibliography}{10}
\newcommand{\enquote}[1]{``#1''}
\providecommand{\url}[1]{\texttt{#1}}
\providecommand{\urlprefix}{URL }
\expandafter\ifx\csname urlstyle\endcsname\relax
  \providecommand{\doi}[1]{DOI \discretionary{}{}{}#1}\else
  \providecommand{\doi}{DOI \discretionary{}{}{}\begingroup
  \urlstyle{rm}\Url}\fi
\providecommand{\eprint}[2][]{\urlprefix\url{#1#2}}

\bibitem{totten_liquid_2017}
Wood, R. J.~K.
\newblock \enquote{Liquid {Impingement} {Erosion}.}
\newblock Totten, G.~E. (ed.). \textit{Friction, {Lubrication}, and {Wear}
  {Technology}}.
\newblock Vol.~18 of \textit{{ASM} {Handbook}}. ASM International (2017): pp.
  302--312.
\newblock \doi{10.31399/asm.hb.v18.a0006378}.

\bibitem{keegan_erosion_2013}
Keegan, M.~H., Nash, D.~H. and Stack, M.~M.
\newblock \enquote{On Erosion Issues Associated with the Leading Edge of Wind
  Turbine Blades.}
\newblock \textit{Journal of Physics D: Applied Physics} Vol.~46 No.~38 (2013):
  p. 383001.
\newblock \doi{10.1088/0022-3727/46/38/383001}.

\bibitem{burson-thomas_water_2019}
Burson-Thomas, C.~B., Wellman, R., Harvey, T.~J. and Wood, R. J.~K.
\newblock \enquote{Water Droplet Erosion of Aeroengine Fan Blades: {The}
  Importance of Form.}
\newblock \textit{Wear} Vol. 426--427 (2019): pp. 507--517.
\newblock \doi{10.1016/j.wear.2018.12.030}.

\bibitem{marzbali_liquidsolid_2023}
Marzbali, M., Yeganehdoust, F., Ibrahim, M., Tarasi, F. and Jadidi, M.
\newblock \enquote{Liquid–{Solid} {Impact} {Mechanism}, {Liquid}
  {Impingement} {Erosion}, and {Erosion}-{Resistant} {Surface} {Engineering}:
  {A} {Review}.}
\newblock \textit{Coatings} Vol.~13 No.~3 (2023): p. 577.
\newblock \doi{10.3390/coatings13030577}.

\bibitem{fyall_practical_1966}
Fyall, A.~A.
\newblock \enquote{Practical {Aspects} of {Rain} {Erosion} of {Aircraft} and
  {Missiles}.}
\newblock \textit{Philosophical Transactions of the Royal Society of London.
  Series A, Mathematical and Physical Sciences} Vol. 260 No. 1110 (1966): pp.
  161--167.
\newblock \doi{10.1098/rsta.1966.0040}.

\bibitem{cook_erosion_1928}
Cook, S.~S.
\newblock \enquote{Erosion by Water-Hammer.}
\newblock \textit{Proceedings of the Royal Society of London. Series A,
  Containing Papers of a Mathematical and Physical Character} Vol. 119 No. 783
  (1928): pp. 481--488.
\newblock \doi{10.1098/rspa.1928.0107}.

\bibitem{ryzhenkov_erosion_2011}
Ryzhenkov, V.~A., Lebedeva, A.~I. and Mednikov, A.~F.
\newblock \enquote{Erosion Wear of the Blades of Wet-Steam Turbine Stages:
  {Present} State of the Problem and Methods for Solving It.}
\newblock \textit{Thermal Engineering} Vol.~58 No.~9 (2011): pp. 713--718.
\newblock \doi{10.1134/S0040601511090138}.

\bibitem{ahmad_experimental_2013}
Ahmad, M., Schatz, M. and Casey, M.~V.
\newblock \enquote{Experimental Investigation of Droplet Size Influence on Low
  Pressure Steam Turbine Blade Erosion.}
\newblock \textit{Wear} Vol. 303 No. 1--2 (2013): pp. 83--86.
\newblock \doi{10.1016/j.wear.2013.03.013}.

\bibitem{gohardani_impact_2011}
Gohardani, O.
\newblock \enquote{Impact of Erosion Testing Aspects on Current and Future
  Flight Conditions.}
\newblock \textit{Progress in Aerospace Sciences} Vol.~47 No.~4 (2011): pp.
  280--303.
\newblock \doi{10.1016/j.paerosci.2011.04.001}.

\bibitem{ibrahim_water_2019}
Ibrahim, M.~E. and Medraj, M.
\newblock \enquote{Water {Droplet} {Erosion} of {Wind} {Turbine} {Blades}:
  {Mechanics}, {Testing}, {Modeling} and {Future} {Perspectives}.}
\newblock \textit{Materials} Vol.~13 No.~1 (2019): p. 157.
\newblock \doi{10.3390/ma13010157}.

\bibitem{ikohagi_advanced_2010}
Ikohagi, T., Ebara, S., Fujisawa, N., Hashizume, H., Iwabuchi, A., Satou, M.,
  Uchidate, M., Yamagata, T. and Yashiro, H.
\newblock \enquote{Advanced Wall Thinning Prediction of Liquid Droplet
  Impingement Erosion.}
\newblock \textit{Proceedings of the {International} {Symposium} on the
  {Ageing} {Management} \& {Maintenance} of {Nuclear} {Power} {Plants}}: pp.
  47--57. 2010.

\bibitem{gioia_optimal_2026}
Gioia, R., Ottaviano, S., Romei, A., Peretto, A., Branchini, L. and Spinelli,
  A.
\newblock \enquote{Optimal {Cycle} and {Turbine} {Design} for {MW}-{Scale}
  {Waste} {Heat} {Recovery} {Organic} {Rankine} {Cycle} with {Partial}
  {Evaporation}.}
\newblock \textit{Journal of Engineering for Gas Turbines and Power} Vol. 148
  No.~3 (2026): p. 031014.
\newblock \doi{10.1115/1.4069578}.

\bibitem{tammone_preliminary_2023}
Tammone, C., Parisi, S. and Haglind, F.
\newblock \enquote{Preliminary {Design} of {Two}-{Phase} {Turbo}-{Expanders}
  for {Partial} {Evaporation} {Organic} {Rankine} {Cycle} {Power} {Systems}.}
\newblock \textit{Proceedings of {ASME} {Turbo} {Expo} 2023, {Volume} {13B}:
  {Turbomachinery} — {Axial} {Flow} {Turbine} {Aerodynamics}}: p.
  V13BT30A017. 2023. American Society of Mechanical Engineers, Boston,
  Massachusetts, USA.
\newblock \doi{10.1115/GT2023-102397}.

\bibitem{rochester_influence_1974}
Rochester, M.~C. and Brunton, J.~H.
\newblock \enquote{Influence of Physical Properties of the Liquid on the
  Erosion of Solids.}
\newblock \textit{Erosion, {Wear}, and {Interfaces} with {Corrosion}}.
\newblock {ASTM} {STP} 567. ASTM (1974): pp. 128--151.

\bibitem{hicks_liquidsolid_2013}
Hicks, P.~D. and Purvis, R.
\newblock \enquote{Liquid–Solid Impacts with Compressible Gas Cushioning.}
\newblock \textit{Journal of Fluid Mechanics} Vol. 735 (2013): pp. 120--149.
\newblock \doi{10.1017/jfm.2013.487}.

\bibitem{tretola_unveiling_2022}
Tretola, G. and Vogiatzaki, K.
\newblock \enquote{Unveiling the Dynamics of Ultra High Velocity Droplet Impact
  on Solid Surfaces.}
\newblock \textit{Scientific Reports} Vol.~12 No.~1 (2022): p. 7416.
\newblock \doi{10.1038/s41598-022-11188-7}.

\bibitem{hwang_high-speed_1977}
Hwang, J.-B.~G. and Hammitt, F.~G.
\newblock \enquote{High-{Speed} {Impact} between {Curved} {Liquid} {Surface}
  and {Rigid} {Flat} {Surface}.}
\newblock \textit{Journal of Fluids Engineering} Vol.~99 No.~2 (1977): pp.
  396--404.
\newblock \doi{10.1115/1.3448774}.

\bibitem{haller_computational_2002}
Haller, K.~K., Ventikos, Y., Poulikakos, D. and Monkewitz, P.~A.
\newblock \enquote{Computational Study of High-Speed Liquid Droplet Impact.}
\newblock \textit{Journal of Applied Physics} Vol.~92 No.~5 (2002): pp.
  2821--2828.
\newblock \doi{10.1063/1.1495533}.

\bibitem{sanada_computational_2011}
Sanada, T., Ando, K. and Colonius, T.
\newblock \enquote{A {Computational} {Study} of {High}-{Speed} {Droplet}
  {Impact}.}
\newblock \textit{Fluid Dynamics \& Materials Processing} Vol.~7 No.~4 (2011):
  pp. 329--340.
\newblock \doi{10.3970/fdmp.2011.007.329}.

\bibitem{sarker_numerical_2026}
Sarker, A., Sukumaran, A. and Jarrahbashi, D.
\newblock \enquote{Numerical {Analysis} of {High}-{Speed} {Droplet}
  {Impingement}.}
\newblock \textit{{AIAA} {SCITECH} 2026 {Forum}}.
\newblock {AIAA} {SciTech} {Forum}. American Institute of Aeronautics and
  Astronautics (2026).
\newblock \doi{10.2514/6.2026-2824}.

\bibitem{marzbali_high-speed_2020}
Marzbali, M. and Dolatabadi, A.
\newblock \enquote{High-Speed Droplet Impingement on Dry and Wetted
  Substrates.}
\newblock \textit{Physics of Fluids} Vol.~32 No.~11 (2020): p. 112101.
\newblock \doi{10.1063/5.0020977}.

\bibitem{gonzalez-avila_pressure_2024}
Gonzalez-Avila, S.~R., Zeng, Q. and Ohl, C.-D.
\newblock \enquote{Pressure and Wall Shear Stress from High-Speed Droplet
  Impact.}
\newblock \textit{International Journal of Multiphase Flow} Vol. 181 (2024): p.
  104981.
\newblock \doi{10.1016/j.ijmultiphaseflow.2024.104981}.

\bibitem{liu_simulation_2024}
Liu, Y., Chu, X., Yang, G. and Weigand, B.
\newblock \enquote{Simulation and Analytical Modeling of High-Speed Droplet
  Impact onto a Surface.}
\newblock \textit{Physics of Fluids} Vol.~36 No.~1 (2024): p. 012137.
\newblock \doi{10.1063/5.0186883}.

\bibitem{marzbali_effect_2025}
Marzbali, M. and Tembely, M.
\newblock \enquote{Effect of Stagnation Flow on High-Speed Droplet Impact
  Containing Gaseous Cavities.}
\newblock \textit{Physics of Fluids} Vol.~37 No.~4 (2025): p. 042113.
\newblock \doi{10.1063/5.0264014}.

\bibitem{soulard_high_2021}
Soulard, L., Durand, O., Prat, R. and Carrard, T.
\newblock \enquote{High Velocity Impact of a Spherical Particle on a Surface:
  {Theory} and Simulation of the Jet Formation.}
\newblock \textit{Journal of Applied Physics} Vol. 129 No.~20 (2021): p.
  205104.
\newblock \doi{10.1063/5.0046250}.

\bibitem{pilch_use_1987}
Pilch, M. and Erdman, C.~A.
\newblock \enquote{Use of Breakup Time Data and Velocity History Data to
  Predict the Maximum Size of Stable Fragments for Acceleration-Induced Breakup
  of a Liquid Drop.}
\newblock \textit{International Journal of Multiphase Flow} Vol.~13 No.~6
  (1987): pp. 741--757.
\newblock \doi{10.1016/0301-9322(87)90063-2}.

\bibitem{heymann_high-speed_1969}
Heymann, F.~J.
\newblock \enquote{High-{Speed} {Impact} between a {Liquid} {Drop} and a
  {Solid} {Surface}.}
\newblock \textit{Journal of Applied Physics} Vol.~40 No.~13 (1969): pp.
  5113--5122.
\newblock \doi{10.1063/1.1657361}.

\bibitem{lesser_analytic_1981}
Lesser, M.~B.
\newblock \enquote{Analytic Solutions of Liquid-Drop Impact Problems.}
\newblock \textit{Proceedings of the Royal Society of London. Series A,
  Mathematical and Physical Sciences} Vol. 377 No. 1770 (1981): pp. 289--308.
\newblock \doi{10.1098/rspa.1981.0125}.

\bibitem{field_studies_1985}
Field, J.~E., Lesser, M.~B. and Dear, J.~P.
\newblock \enquote{Studies of Two-Dimensional Liquid-Wedge Impact and Their
  Relevance to Liquid-Drop Impact Problems.}
\newblock \textit{Proceedings of the Royal Society of London. Series A,
  Mathematical and Physical Sciences} Vol. 401 No. 1821 (1985): pp. 225--249.
\newblock \doi{10.1098/rspa.1985.0096}.

\bibitem{lesser_impact_1983}
Lesser, M.~B. and Field, J.~E.
\newblock \enquote{The {Impact} of {Compressible} {Liquids}.}
\newblock \textit{Annual Review of Fluid Mechanics} Vol.~15 No.~1 (1983): pp.
  97--122.
\newblock \doi{10.1146/annurev.fl.15.010183.000525}.

\bibitem{field_liquid_1999}
Field, J.~E.
\newblock \enquote{Liquid Impact: Theory, Experiment, Applications.}
\newblock \textit{Wear} Vol. 233--235 (1999): pp. 1--12.
\newblock \doi{10.1016/S0043-1648(99)00189-1}.

\bibitem{adler_liquid_1977}
Adler, W.~F.
\newblock \enquote{Liquid Drop Collisions on Deformable Media.}
\newblock \textit{Journal of Materials Science} Vol.~12 No.~6 (1977): pp.
  1253--1271.
\newblock \doi{10.1007/BF02426864}.

\bibitem{burson-thomas_importance_2019}
Burson-Thomas, C.~B., Wellman, R., Harvey, T.~J. and Wood, R. J.~K.
\newblock \enquote{Importance of {Surface} {Curvature} in {Modeling} {Droplet}
  {Impingement} on {Fan} {Blades}.}
\newblock \textit{Journal of Engineering for Gas Turbines and Power} Vol. 141
  No.~3 (2019): p. 031005.
\newblock \doi{10.1115/1.4041149}.

\bibitem{field_effects_1989}
Field, J.~E., Dear, J.~P. and Ogren, J.-E.
\newblock \enquote{The Effects of Target Compliance on Liquid Drop Impact.}
\newblock \textit{Journal of Applied Physics} Vol.~65 No.~2 (1989): pp.
  533--540.
\newblock \doi{10.1063/1.343136}.

\bibitem{riboux_experiments_2014}
Riboux, G. and Gordillo, J.~M.
\newblock \enquote{Experiments of {Drops} {Impacting} a {Smooth} {Solid}
  {Surface}: {A} {Model} of the {Critical} {Impact} {Speed} for {Drop}
  {Splashing}.}
\newblock \textit{Physical Review Letters} Vol. 113 No.~2 (2014): p. 024507.
\newblock \doi{10.1103/PhysRevLett.113.024507}.

\bibitem{bowden_brittle_1964}
Bowden, F.~P. and Field, J.~E.
\newblock \enquote{The {Brittle} {Fracture} of {Solids} by {Liquid} {Impact},
  by {Solid} {Impact}, and by {Shock}.}
\newblock \textit{Proceedings of the Royal Society of London. Series A,
  Mathematical and Physical Sciences} Vol. 282 No. 1390 (1964): pp. 331--352.
\newblock \doi{10.1098/rspa.1964.0236}.

\bibitem{obreschkow_confined_2011}
Obreschkow, D., Dorsaz, N., Kobel, P., de~Bosset, A., Tinguely, M., Field,
  J.~E. and Farhat, M.
\newblock \enquote{Confined Shocks inside Isolated Liquid Volumes: {A} New Path
  of Erosion?}
\newblock \textit{Physics of Fluids} Vol.~23 No.~10 (2011): p. 101702.
\newblock \doi{10.1063/1.3647583}.

\bibitem{wu_high-speed_2018}
Wu, W., Xiang, G. and Wang, B.
\newblock \enquote{On High-Speed Impingement of Cylindrical Droplets upon Solid
  Wall Considering Cavitation Effects.}
\newblock \textit{Journal of Fluid Mechanics} Vol. 857 (2018): pp. 851--877.
\newblock \doi{10.1017/jfm.2018.753}.

\bibitem{field_cavitation_2012}
Field, J.~E., Camus, J.-J., Tinguely, M., Obreschkow, D. and Farhat, M.
\newblock \enquote{Cavitation in Impacted Drops and Jets and the Effect on
  Erosion Damage Thresholds.}
\newblock \textit{Wear} Vol. 290--291 (2012): pp. 154--160.
\newblock \doi{10.1016/j.wear.2012.03.006}.

\bibitem{heymann_shock_1968}
Heymann, F.~J.
\newblock \enquote{On the {Shock} {Wave} {Velocity} and {Impact} {Pressure} in
  {High}-{Speed} {Liquid}-{Solid} {Impact}.}
\newblock \textit{Journal of Basic Engineering} Vol.~90 No.~3 (1968): pp.
  400--402.
\newblock \doi{10.1115/1.3605114}.

\bibitem{ackeret_experimental_1945}
Ackeret, J.
\newblock \enquote{Experimental and Theoretical Investigations of Cavitation in
  Water.}
\newblock Technical {Memorandum} 1078.
\newblock National Advisory Committee for Aeronautics, Washington, DC.
\newblock 1945.
\newblock Translation of Technische Mechanik und Thermodynamik 1 (1930).

\bibitem{burson-thomas_investigating_2023}
Burson-Thomas, C.~B., Harvey, T.~J., Fletcher, L., Wellman, R., Pierron, F. and
  Wood, R. J.~K.
\newblock \enquote{Investigating High-Speed Liquid Impingement with Full-Field
  Measurements.}
\newblock \textit{Proceedings of the Royal Society A: Mathematical, Physical
  and Engineering Sciences} Vol. 479 No. 2277 (2023): p. 20230023.
\newblock \doi{10.1098/rspa.2023.0023}.

\bibitem{cheng_drop_2022}
Cheng, X., Sun, T.-P. and Gordillo, L.
\newblock \enquote{Drop {Impact} {Dynamics}: {Impact} {Force} and {Stress}
  {Distributions}.}
\newblock \textit{Annual Review of Fluid Mechanics} Vol.~54 No.~1 (2022): pp.
  57--81.
\newblock \doi{10.1146/annurev-fluid-030321-103941}.

\bibitem{cioffi_extension_2026}
Cioffi, A., Parisi, S., Agromayor, R. and Haglind, F.
\newblock \enquote{Extension of the {Method} of {Characteristics} for the
  {Design} of {Supersonic} {Stators} in {Two}‐{Phase} {Turbines}.}
\newblock \textit{Journal of Turbomachinery}  (2026): p. e70010{.
  }\doi{10.1002/jotu.70010}.

\bibitem{welch_new_2009}
Welch, P. and Boyle, P.
\newblock \enquote{New {Turbines} to {Enable} {Efficient} {Geothermal} {Power}
  {Plants}.}
\newblock \textit{Geothermal Resources Council Transactions} Vol.~33 (2009):
  pp. 765--772.

\bibitem{elliott_theory_1982}
Elliott, D.~G.
\newblock \enquote{Theory and {Tests} of {Two}-{Phase} {Turbines}.}
\newblock {JPL} {Publication} 81-105.
\newblock Jet Propulsion Laboratory, California Institute of Technology,
  Pasadena, CA.
\newblock 1982.
\newblock \doi{10.2172/5346135}.

\bibitem{parisi_design_2026}
Parisi, S., Agromayor, R., Desai, N.~B. and Haglind, F.
\newblock \enquote{Design of a {Test} {Rig} for {Two}-{Phase} {Turbo}-Expander
  {Characterization}.}
\newblock \textit{Proceedings of {ECOS} 2026 - {The} 39th {International}
  {Conference} on {Efficiency}, {Cost}, {Optimization}, {Simulation} and
  {Environmental} {Impact} of {Energy} {Systems}}: pp. 1--12. 2026. Constanța,
  Romania.

\bibitem{morsi_investigation_1972}
Morsi, S.~A. and Alexander, A.~J.
\newblock \enquote{An Investigation of Particle Trajectories in Two-Phase Flow
  Systems.}
\newblock \textit{Journal of Fluid Mechanics} Vol.~55 No.~2 (1972): pp.
  193--208.
\newblock \doi{10.1017/S0022112072001806}.

\bibitem{gepperth_ligament_2012}
Gepperth, S., Müller, A., Koch, R. and Bauer, H.-J.
\newblock \enquote{Ligament and {Droplet} {Characteristics} in {Prefilming}
  {Airblast} {Atomization}.}
\newblock \textit{Proceedings of the 12th {Triennial} {International}
  {Conference} on {Liquid} {Atomization} and {Spray} {Systems} ({ICLASS}
  2012)}: pp. 1--8. 2012. Heidelberg, Germany.

\bibitem{safiullah_investigation_2025}
{Safiullah}, McDonell, V., Tabata, S. and Senoo, S.
\newblock \enquote{Investigation of {Liquid} {Film} {Atomization} from the
  {Trailing} {Edge} of an {Airfoil} in a {High}-{Speed} {Flow}---{Effect} of
  {Trailing} {Edge} {Thickness}.}
\newblock \textit{Journal of Engineering for Gas Turbines and Power} Vol. 148
  No.~3 (2026): p. 031004.
\newblock \doi{10.1115/1.4069583}.

\bibitem{gedanitz_speed_2015}
Gedanitz, H., Dávila, M.~J. and Lemmon, E.~W.
\newblock \enquote{Speed of Sound Measurements and a Fundamental Equation of
  State for Cyclopentane.}
\newblock \textit{Journal of Chemical \& Engineering Data} Vol.~60 No.~5
  (2015): pp. 1331--1337.
\newblock \doi{10.1021/je5010164}.

\bibitem{wagner_iapws_2002}
Wagner, W. and Pruß, A.
\newblock \enquote{The {IAPWS} {Formulation} 1995 for the {Thermodynamic}
  {Properties} of {Ordinary} {Water} {Substance} for {General} and {Scientific}
  {Use}.}
\newblock \textit{Journal of Physical and Chemical Reference Data} Vol.~31
  No.~2 (2002): pp. 387--535.
\newblock \doi{10.1063/1.1461829}.

\bibitem{lemmon_thermodynamic_2000}
Lemmon, E.~W., Jacobsen, R.~T., Penoncello, S.~G. and Friend, D.~G.
\newblock \enquote{Thermodynamic {Properties} of {Air} and {Mixtures} of
  {Nitrogen}, {Argon}, and {Oxygen} from 60 to 2000 {K} at {Pressures} to 2000
  {MPa}.}
\newblock \textit{Journal of Physical and Chemical Reference Data} Vol.~29
  No.~3 (2000): pp. 331--385.
\newblock \doi{10.1063/1.1285884}.

\bibitem{bell_pure_2014}
Bell, I.~H., Wronski, J., Quoilin, S. and Lemort, V.
\newblock \enquote{Pure and Pseudo-Pure Fluid Thermophysical Property
  Evaluation and the Open-Source Thermophysical Property Library {CoolProp}.}
\newblock \textit{Industrial \& Engineering Chemistry Research} Vol.~53 No.~6
  (2014): pp. 2498--2508.
\newblock \doi{10.1021/ie4033999}.

\bibitem{murnaghan_compressibility_1944}
Murnaghan, F.~D.
\newblock \enquote{The {Compressibility} of {Media} under {Extreme}
  {Pressures}.}
\newblock \textit{Proceedings of the National Academy of Sciences} Vol.~30
  No.~9 (1944): pp. 244--247.
\newblock \doi{10.1073/pnas.30.9.244}.

\bibitem{cole_underwater_1948}
Cole, R.~H.
\newblock \textit{Underwater {Explosions}}.
\newblock Princeton University Press, Princeton, NJ (1948).

\bibitem{dymond_tait_1988}
Dymond, J.~H. and Malhotra, R.
\newblock \enquote{The {Tait} Equation: 100 Years On.}
\newblock \textit{International Journal of Thermophysics} Vol.~9 No.~6 (1988):
  pp. 941--951.
\newblock \doi{10.1007/BF01133262}.

\bibitem{ansys_fluent_theory_2023}
{ANSYS, Inc.}
\newblock \enquote{Ansys {Fluent} {Theory} {Guide}.}
\newblock Release 2023 {R2}.
\newblock ANSYS, Inc., Canonsburg, PA.
\newblock 2023.

\bibitem{hirt_volume_1981}
Hirt, C.~W. and Nichols, B.~D.
\newblock \enquote{Volume of Fluid ({VOF}) Method for the Dynamics of Free
  Boundaries.}
\newblock \textit{Journal of Computational Physics} Vol.~39 No.~1 (1981): pp.
  201--225.
\newblock \doi{10.1016/0021-9991(81)90145-5}.

\bibitem{brackbill_continuum_1992}
Brackbill, J.~U., Kothe, D.~B. and Zemach, C.
\newblock \enquote{A Continuum Method for Modeling Surface Tension.}
\newblock \textit{Journal of Computational Physics} Vol. 100 No.~2 (1992): pp.
  335--354.
\newblock \doi{10.1016/0021-9991(92)90240-Y}.

\bibitem{ansys_fluent_users_2023}
{ANSYS, Inc.}
\newblock \enquote{Ansys {Fluent} {User}'s {Guide}.}
\newblock Release 2023 {R2}.
\newblock ANSYS, Inc., Canonsburg, PA.
\newblock 2023.

\bibitem{guo_implementation_2015}
Guo, Z., Fletcher, D.~F. and Haynes, B.~S.
\newblock \enquote{Implementation of a Height Function Method to Alleviate
  Spurious Currents in {CFD} Modelling of Annular Flow in Microchannels.}
\newblock \textit{Applied Mathematical Modelling} Vol.~39 No.~16 (2015): pp.
  4665--4686.
\newblock \doi{10.1016/j.apm.2015.04.022}.

\bibitem{vignolo_cortabarria_eliminating_2026}
Vignolo~Cortabarría, A., Persico, G. and Nowell, D.
\newblock \enquote{Eliminating {Aero}-{Acoustic} {Initialization} {Artefacts}
  in {Compressible} {High}-{Speed} {Droplet} {Impact} {Simulations}.} (2026).
\newblock \doi{10.2139/ssrn.7274316}.
\newblock Accepted for publication in the International Journal of Multiphase
  Flow.

\bibitem{johnson_flow_1999}
Johnson, T.~A. and Patel, V.~C.
\newblock \enquote{Flow past a Sphere up to a {Reynolds} Number of 300.}
\newblock \textit{Journal of Fluid Mechanics} Vol. 378 (1999): pp. 19--70.
\newblock \doi{10.1017/S0022112098003206}.

\bibitem{loth_supersonic_2021}
Loth, E., Daspit, J.~T., Jeong, M., Nagata, T. and Nonomura, T.
\newblock \enquote{Supersonic and {Hypersonic} {Drag} {Coefficients} for a
  {Sphere}.}
\newblock \textit{AIAA Journal} Vol.~59 No.~8 (2021): pp. 3261--3274.
\newblock \doi{10.2514/1.J060153}.

\bibitem{celik_procedure_2008}
Celik, I.~B., Ghia, U., Roache, P.~J. and Freitas, C.~J.
\newblock \enquote{Procedure for Estimation and Reporting of Uncertainty Due to
  Discretization in {CFD} Applications.}
\newblock \textit{Journal of Fluids Engineering} Vol. 130 (2008): p. 078001.
\newblock \doi{10.1115/1.2960953}.

\bibitem{kennedy_damage_2000}
Kennedy, C.~F. and Field, J.~E.
\newblock \enquote{Damage Threshold Velocities for Liquid Impact.}
\newblock \textit{Journal of Materials Science} Vol.~35 No.~21 (2000): pp.
  5331--5339.
\newblock \doi{10.1023/A:1004842828161}.

\bibitem{ibrahim_prediction_2022}
Ibrahim, M.~E. and Medraj, M.
\newblock \enquote{Prediction and Experimental Evaluation of the Threshold
  Velocity in Water Droplet Erosion.}
\newblock \textit{Materials \& Design} Vol. 213 (2022): p. 110312.
\newblock \doi{10.1016/j.matdes.2021.110312}.

\bibitem{hao_hydrodynamic_2026}
Hao, H., Chen, H., Xu, S., Charalambides, M.~N., Sergis, A., Taylor, A. M.
  K.~P., Chen, H., Wang, B. and Hardalupas, Y.
\newblock \enquote{Hydrodynamic and Material Response to Droplet Impact on
  Coated Turbine Blades: Implications for Cavitation Erosion.}
\newblock \textit{Journal of Fluid Mechanics} Vol. 1038 (2026): p. A46.
\newblock \doi{10.1017/jfm.2026.11727}.

\bibitem{heymann_conclusions_1979}
Heymann, F.~J.
\newblock \enquote{Conclusions from the {ASTM} Interlaboratory Test Program
  with Liquid Impact Erosion Facilities.}
\newblock \textit{Proceedings of the {Fifth} {International} {Conference} on
  {Erosion} by {Liquid} and {Solid} {Impact}}: pp. 20\_1--20\_10. 1979.
  Cambridge, UK.

\bibitem{hoksbergen_springer_2022}
Hoksbergen, N., Akkerman, R. and Baran, I.
\newblock \enquote{The {Springer} {Model} for {Lifetime} {Prediction} of {Wind}
  {Turbine} {Blade} {Leading} {Edge} {Protection} {Systems}: {A} {Review} and
  {Sensitivity} {Study}.}
\newblock \textit{Materials} Vol.~15 No.~3 (2022): p. 1170.
\newblock \doi{10.3390/ma15031170}.

\bibitem{slot_fatiguebased_2021}
Slot, H., Matthews, D., Schipper, D. and van~der Heide, E.
\newblock \enquote{Fatigue‐Based Model for the Droplet Impingement Erosion
  Incubation Period of Metallic Surfaces.}
\newblock \textit{Fatigue \& Fracture of Engineering Materials \& Structures}
  Vol.~44 No.~1 (2021): pp. 199--211.
\newblock \doi{10.1111/ffe.13352}.

\end{thebibliography}
\end{document}